\documentclass[journal, onecolumn]{IEEEtran}

\usepackage[utf8]{inputenc}
\usepackage[T1]{fontenc}
\usepackage{lmodern}

\usepackage{amsmath, amssymb, amsfonts, amsthm}
\usepackage{mathtools}
\usepackage{MnSymbol}
\usepackage{bm}
\usepackage{nicematrix}
\usepackage{bbm}
\usepackage{braket}
\usepackage{mathrsfs}

\usepackage{graphicx}
\usepackage{booktabs}
\usepackage{array}
\usepackage{enumitem}
\usepackage{algorithm}
\usepackage{algpseudocode}
\usepackage{float}
\usepackage{verbatim}
\usepackage{tikz}
\usepackage{tikz-cd}

\usepackage{xcolor}
\usepackage[normalem]{ulem}
\usepackage{setspace}
\usepackage{cite}
\usepackage[colorlinks=true, linkcolor=blue, citecolor=blue, urlcolor=blue, linktoc=all]{hyperref}
\usepackage{orcidlink}
\usepackage{cleveref} 
\theoremstyle{definition}
\newtheorem{definition}{Definition}[section]
\newtheorem{example}[definition]{Example}

\theoremstyle{plain}
\newtheorem{theorem}{Theorem}[section]
\newtheorem{lemma}[theorem]{Lemma}
\newtheorem{corollary}[theorem]{Corollary}
\newtheorem{proposition}[theorem]{Proposition}

\theoremstyle{remark}
\newtheorem{remark}{Remark}[section]

\begin{document}

\title{Euclidean and Symplectic Self-Orthogonality of Multi-twisted Codes and Applications to Quantum Stabilizer Codes}
% \title{New Quantum codes using Multi-twisted Codes}

\author{Kislaya Tiwari\,\orcidlink{0009-0005-3287-273X} and Ritumoni Sarma\,\orcidlink{0000-0002-8668-1948}% <-this % stops a space
\thanks{K. Tiwari and R. Sarma are with the Department of Mathematics, Indian Institute of Technology Delhi, Hauz Khas, New Delhi-110016, India (e-mail: kislayatiwari@gmail.com; ritumoni407@gmail.com).}%
}

\maketitle

\begin{abstract}
Multi-twisted (MT) codes were introduced as a generalization of quasi-cyclic (QC) and quasi-twisted (QT) codes, which are well-known sources of good classical ingredients for the construction of quantum stabilizer codes. In this article, 
we establish an improved necessary and sufficient criterion for Euclidean self-orthogonality using $\mathbb F_q$-linear maps between the spaces corresponding to constituents of an MT-code and its Euclidean dual. Further we present a constituent decomposition of the symplectic dual $(\mathcal{C}^{\perp_s})$ of an MT code $(\mathcal{C})$ and provide a relation between the constituents of $\mathcal{C}$ and those of $\mathcal{C}^{\perp_s}$ and we also derive a necessary and sufficient condition, at the constituent level, for $\mathcal{C}$ to be symplectic self-orthogonal. As an application, we use this characterization to control the dimension of the symplectic hull, and we exploit this control to find a record-breaking ternary quantum code with parameters $[[34,5,10]]_3$, obtained from a nearly symplectic self-orthogonal MT code through the symplectic Construction X. Besides, there are numerous ternary symplectic self-orthogonal and nearly self-orthogonal MT codes whose associated quantum codes match the best known parameters in Grassl's online table.  
\end{abstract}

\begin{IEEEkeywords}
Multi-twisted Codes, Symplectic Dual, Quantum Codes, Quantum Code Construction, Construction X.
\end{IEEEkeywords}

% \tableofcontents

\section{Introduction}\label{sec:intro}

Quantum computing offers the prospect of solving certain problems that lie far
beyond the reach of any classical machine, but the realization of this potential
is severely hindered by the fragility of quantum states, since decoherence,
leakage, and unavoidable imperfections in the physical implementation of gates corrupt quantum information on time scales much shorter than those required for any nontrivial computation. Quantum error-correcting codes (QECCs ) constitute the principal defense against this obstacle. They encode each logical qubit into
a number of physical qubits so that a designed family of errors can be detected and reversed without disturbing the protected information. Following the foundational contributions of Shor, Steane, Calderbank, Gottesman and
others~\cite{CalderbankShor,Steane,CRSS,KetkarKlappenecker,AshikhminKnill,Gottesman}, a rich algebraic theory has emerged in which classical linear codes that are self-orthogonal under a suitable inner product, such as the Euclidean, Hermitian, symplectic or trace-symplectic form, give rise to stabilizer codes whose parameters are governed by those of the classical code together with its dual. The symplectic inner product is of particular importance, since it translates the commutation relations of the Pauli stabilizer generators directly into the orthogonality relations of the underlying classical code. Constructing good QECCs thus reduces to finding classical linear codes that are self-orthogonal with respect to an inner product (in particular, the symplectic one), whose associated quantum code has large minimum distance.

Algebraically structured code families are natural hunting grounds in this search, since their compact descriptions are helpful in both theoretical analysis and large-scale search. Among them, quasi-cyclic (QC) and quasi-twisted (QT) codes possess a rich polynomial structure that often reduces the global self-orthogonality condition either to divisibility conditions on the generator polynomials, in the spirit of Guan, Li and Ma in~\cite{GuanLiMa}, or to a decomposition into constituents over extension fields, in the spirit of Ezerman, Grassl, Ling, {O}zbudak and {O}zkaya in~\cite{EGLOO}. Both approaches have been exploited repeatedly to produce record-breaking quantum codes. Multi-twisted (MT) codes were introduced by Aydin and Halilovic in~\cite{AydinHalilovic} as a common generalization of these families, and their structural decomposition into constituent codes over vector spaces of smaller dimension over extension fields was developed by Sharma, Chauhan and Singh in~\cite{SharmaChauhanSingh} in the Euclidean setting. Later Aydin, Guidotti and Liu in~\cite{AydinGuidottiLiu} constructed good classical and quantum codes from MT codes via the CSS construction, together with a symplectic check applied to an auxiliary additive-code construction, confirming that the added flexibility of MT codes attains parameters inaccessible to the more restricted QC and QT settings. To the best of our knowledge, a constituent-level treatment of the symplectic dual of MT codes with unequal block lengths and independent twist parameters has not yet appeared in the literature, and the recent progress described above suggests the relevance of such a treatment.

This article extends the symplectic line of work to the full multi-twisted generality. Building on the constituent decomposition developed in~\cite{SharmaChauhanSingh}, we first revisit the characterization of Euclidean self-orthogonality and establish an improved necessary and sufficient criterion using $\mathbb F_q$-linear maps between the spaces corresponding to constituents of an MT-code and its Euclidean dual. Further using it we characterize the symplectic dual $\mathcal{C}^{\perp_s}$ of a multi-twisted code $\mathcal{C}$ and provide a relation between the constituents of $\mathcal{C}$ and those of $\mathcal{C}^{\perp_s}$ and using Theorem \ref{thm:corrected-euclidean-criterion} we derive a necessary and sufficient condition, at the constituent level, for $\mathcal{C}$ to be symplectic self-orthogonal. As an application, we use these descriptions to control the hull dimension in a randomized search over MT codes and report several ternary MT codes whose associated quantum codes attain the best-known minimum distances recorded in Grassl's tables~\cite{Grassl}.  Most notably, it produced a record-breaking ternary quantum code with parameters $[[34, 5, 10]]_3$. Prior to this work, the highest known minimum distance for $n=34$ and $k=5$ recorded in Grassl's table~\cite{Grassl} was 9.

Section~\ref{sec:prelim} fixes notation and recalls the constituent decomposition of
multi-twisted codes, the symplectic inner products, and the
quantum-code constructions of~\cite{EGLOO} used in this paper.
Section~\ref{sec:sympl} develops the symplectic dual characterization at the
constituent level. Section~\ref{sec:quantum-search} applies these results to the
construction of quantum codes via Theorem~\ref{thm:symp-construction} and
Theorem~\ref{thm:constructionX}, describes the randomized search, and reports the codes obtained over
$\mathbb{F}_3$. Section~\ref{sec:conclusion} concludes with directions for further
work.
%========================== PRELIMINARIES ==========================
\section{Preliminaries}\label{sec:prelim}

Throughout, let $\mathbb{F}_q$ denote the finite field of order $q$, where $q$ is a
prime power. For a vector $\bar{a}\in\mathbb{F}_q^N$ we write $\mathrm{wt}(\bar{a})$ for its
Hamming weight, and for a linear code $\mathcal{C}\subseteq\mathbb{F}_q^N$ we denote by
$\dim_{\mathbb{F}_q}\mathcal{C}$ its dimension over $\mathbb{F}_q$ and by $d(\mathcal{C})$ its minimum Hamming distance. By $\langle \cdot , \cdot \rangle_E$ we denote the standard Euclidean inner product.

\subsection{Multi-twisted codes}

\noindent We follow the framework of ~\cite{AydinHalilovic} and ~\cite{SharmaChauhanSingh}. For a positive integer $\ell$ and positive integers $m_1,m_2,\dots,m_\ell$ with
$\gcd(m_i,q)=1$ ($1 \leq i \leq \ell$), let $n=\sum_{i=1}^{\ell}m_i$. Fix
$\Lambda=(\lambda_1,\lambda_2,\dots,\lambda_\ell)$ and $\Lambda^{'}=(\lambda_1^{-1},\lambda_2^{-1},\dots,\lambda_\ell^{-1})$  where $\lambda_i\in\mathbb{F}_q^{\times}$.
The \emph{$\Lambda$-multi-twisted $\mathbb{F}_q[x]$-module} is given by
\[
V \;=\; \prod_{i=1}^{\ell}\frac{\mathbb{F}_q[x]}{\langle x^{m_i}-\lambda_i\rangle}.
\]
Consider the $\mathbb{F}_q$-linear isomorphism $\varphi : \mathbb{F}_q^{\,n}\rightarrow V$ which is defined for all $\bar{a}\in \mathbb{F}_q^n$ by 
\begin{equation} \label{eq:crt_iso}
       \varphi(\bar{a})=
       \bigl(a_1(x),\dots,a_\ell(x)\bigr),
\end{equation}
where
 \[\bar{a}=(a_{1,0},\dots,a_{1,m_1-1};\,\dots;\,a_{\ell,0},\dots,a_{\ell,m_\ell-1})
\qquad \textnormal{ and }\qquad a_i(x)=\sum_{j=0}^{m_i-1}a_{i,j}x^{j}.\]

\begin{definition}\label{def:MT}
A linear code $\mathcal C\subseteq\mathbb F_q^n$ is a \emph{$\Lambda$-multi-twisted (MT) code} if $\varphi(\mathcal C)$ is an $\mathbb F_q[x]$-submodule of $V$; equivalently, if for every
\[
\bar{c}=(c_{1,0},\dots,c_{1,m_1-1};\,\dots;\,c_{\ell,0},\dots,c_{\ell,m_\ell-1})\in \mathcal{C},
\]
its \emph{$\Lambda$-multi-twisted shift}
\[
T_\Lambda(\bar{c})=
\bigl(\lambda_1 c_{1,m_1-1},c_{1,0},\dots,c_{1,m_1-2};\,\dots;\,
\lambda_\ell c_{\ell,m_\ell-1},c_{\ell,0},\dots,c_{\ell,m_\ell-2}\bigr)
\]
belongs to $\mathcal{C}$. Under $\varphi$ (Eq. \eqref{eq:crt_iso}),  the effect of $T_\Lambda$ is the
multiplication by $x$, that is,  $T_\Lambda(\bar{c})\leftrightarrow x\cdot c(x)$.
\end{definition}

Special cases recover certain familiar families: $\ell=1$ gives constacyclic codes;
$m_1=\dots=m_\ell$ with $\lambda_1=\dots=\lambda_\ell$ gives quasi-twisted codes;
and $\lambda_1=\dots=\lambda_\ell=1$ gives generalized quasi-cyclic
codes.
%%%%%%%%%%%%%%%%%%%%%%%%%%%%%
\subsection{Direct sum decomposition and Euclidean dual of multi-twisted codes}
\label{subsec:decomp_dual}

We recall the algebraic decomposition of multi-twisted codes and their Euclidean duals as developed in~\cite[Section 3 and Section 4]{SharmaChauhanSingh}.

Let $g_1(x),\dots,g_r(x)$ be the distinct monic irreducible factors over
$\mathbb{F}_q$ of $\prod\limits_{i=1}^{\ell} (x^{m_i}-\lambda_i)$. For $1 \leq \omega \leq r$ put $d_\omega=\deg g_\omega,$
 set  $F_\omega=\mathbb{F}_q[x]/\langle g_\omega(x)\rangle\cong
\mathbb{F}_{q^{d_\omega}}$ and for $1\le i\le\ell,$ let
\begin{equation}
\label{eq:eps_w_i}
    \epsilon_{\omega,i}=
    \begin{cases}
    1 & \text{if } g_\omega(x)\mid x^{m_i}-\lambda_i,\\[2pt]
    0 & \text{otherwise,}
    \end{cases}
    \qquad ~ \textnormal{ and }~\qquad
    \epsilon_\omega=\sum_{i=1}^{\ell}\epsilon_{\omega,i}.
\end{equation}
We refer to $\epsilon_{\omega, i}$ (which is $0$ or $1$) as the {\it multiplicity} of $g_\omega$ at the $i$-th position.  
Let 
\begin{equation} \label{eq:VisoGw}
\mathcal{G}_\omega=\bigl(\epsilon_{\omega,1}F_\omega,\,
    \epsilon_{\omega,2}F_\omega,\,\dots,\,
    \epsilon_{\omega,\ell}F_\omega\bigr).
\end{equation}
We identify $V$ as $\bigoplus_\omega \mathcal{G}_\omega$ via the ring isomorphism $\pi : V \, \rightarrow \, \bigoplus_\omega \mathcal{G}_\omega$ defined as 
\begin{equation}
\label{eq:V_mapsto_Gw}
    (a_1(x), \cdots , a_{\ell}(x)) \mapsto \sum_{\omega =1}^r (\epsilon_{\omega,1} \; a_1(x) + \langle  g_\omega(x) \rangle , \cdots , \epsilon_{\omega,\ell} \; a_\ell(x) + \langle  g_\omega(x) \rangle ).
\end{equation}
 
\begin{theorem}[{\cite[Thm.~3.1]{SharmaChauhanSingh}}]\label{thm:scs-decomp}
Let $\mathcal{C}$ be a $\Lambda$-MT code of length $n$ over $\mathbb{F}_q$, generated as an $\mathbb{F}_q[x]$-submodule of $V$ by $\{(a_{d,1}(x),\dots,a_{d,\ell}(x)):1\le d\le k\}$. Then $\mathcal{C}$ can be uniquely expressed as
$\mathcal{C}=\bigoplus_{\omega=1}^{r}\mathcal{C}_\omega$, where for $1\le \omega\le r$ the constituent $\mathcal{C}_\omega$
is a $F_\omega$-linear code of length $\ell$, given by 
\[
\mathcal{C}_\omega=\operatorname{Span}_{F_\omega}
\bigl\{(\epsilon_{\omega,1}a_{d,1}(\alpha_\omega),\dots,\epsilon_{\omega,\ell}a_{d,\ell}(\alpha_\omega))\in \mathcal{G}_\omega:1\le d\le k\bigr\}
\]
%where $\alpha_\omega:=x+\langle g_\omega(x)\rangle\in F_\omega$.
where $\alpha_\omega$ is a zero of $g_\omega (x)$ in $F_\omega$. Furthermore, we have $\dim_{\mathbb{F}_q}\mathcal{C}=\sum_{\omega=1}^{r}d_\omega\dim_{F_\omega}\mathcal{C}_\omega$.
Conversely, if $\mathcal D_\omega\subseteq\mathcal G_\omega$ is an $F_\omega$-linear subspace for every $1\le\omega\le r$, then
\[
\mathcal D
:=
\varphi^{-1}\!\left(
\pi^{-1}\!\left(\bigoplus_{\omega=1}^{r}\mathcal D_\omega\right)
\right)
\subseteq\mathbb F_q^n
\]
is a $\Lambda$-multi-twisted code of length $n$ over $\mathbb F_q$.

\end{theorem}

\noindent The codes $\mathcal{C}_1, \mathcal{C}_2, \cdots , \mathcal{C}_r$ in Theorem~\ref{thm:scs-decomp} are called the \emph{consituents} of $\mathcal{C}.$ Let $V'$ be the
$\Lambda^{-1}$-MT module $\prod_{i=1}^{\ell} V_i^{'}$ where  $V_i^{'} = \mathbb{F}_q[x]/\langle x^{m_i}-\lambda_i^{-1}\rangle$. Let $m$ be the order of the polynomial 
$\operatorname{lcm}[x^{m_1}-\lambda_1,\dots,x^{m_\ell}-\lambda_\ell]$ in
$\mathbb{F}_q[x]$, so that $$m=\textnormal{lcm}(m_1\,{\textnormal ord}(\lambda_1), m_2\,{\textnormal ord}(\lambda_2), \dots, m_\ell\,{\textnormal ord}(\lambda_\ell))~ \textnormal{ and } T_\Lambda^{m}=I=T_{\Lambda^{-1}}^{m}.$$ For each $1\le i\le \ell,$ define
the \emph{conjugation} $\overline{\phantom{x}}:V_i'\to V_i$ by
$\overline{b_i(x)}=b_i(x^{-1})$,  where $x^{-1}=\lambda_i^{-1}x^{m_i-1}$ in $V_i:=\mathbb F_q[x]/\langle x^{m_i}-\lambda_i\rangle$, and define
\begin{equation}\label{eq:scs-form}
(\cdot,\cdot):V\times V'\longrightarrow\frac{\mathbb{F}_q[x]}{\langle x^{m}-1\rangle},
\qquad \text{as} \qquad
(a(x),b(x))=\sum_{i=1}^{\ell}\lambda_i\,a_i(x)\,\overline{b_i(x)}\,
\frac{x^{m}-1}{x^{m_i}-\lambda_i}.
\end{equation}

\begin{lemma}[{\cite[Lem.~3.1]{SharmaChauhanSingh}}]\label{lem:scs-form}
For $a(x)\in V$ and $b(x)\in V'$,
\[
(a(x),b(x))
=\sum_{j=0}^{m-1}\bigl\langle \bar{a},T_{\Lambda^{-1}}^{\,j}(\bar{b})\bigr\rangle_E\,x^{j}
=\langle \bar{b},\bar{a}\rangle_E+\sum_{j=1}^{m-1}\bigl\langle \bar{b},T_{\Lambda}^{\,m-j}(\bar{a})\bigr\rangle_E\,x^{j}
\quad\text{in }\frac{\mathbb{F}_q[x]}{\langle x^{m}-1\rangle},
\]
and $(\cdot,\cdot)$ is a non-degenerate. The pairing $(\cdot,\cdot)$ is non-degenerate and satisfies
\[
(f(x)a(x),h(x)b(x))
=
f(x)h(x^{-1})(a(x),b(x))
\]
for all $f,h\in\mathbb F_q[x]$, where
$x^{-1}=x^{m-1}$ in
$\mathbb F_q[x]/\langle x^m-1\rangle$.
% Hermitian $\overline{\phantom{x}}$-sesquilinear form on $V\times V'$.
\end{lemma}

\begin{proposition}[{\cite[Prop.~3.1]{SharmaChauhanSingh}}]
If $\mathcal{C} \subseteq V$ is a $\Lambda$-multi-twisted code of length $n$ over $\mathbb{F}_q$, then its dual code
$\mathcal{C}^{\perp}\subseteq V'$ is a $\Lambda'$-multi-twisted code of length $n$ over $\mathbb{F}_q$ and is given by $\mathcal{C}^{\perp} = \left\{ b(x)\in V' \,:\, (a(x),b(x))=0 \text{ for all } a(x)\in \mathcal{C}
\right\}.$
\end{proposition}

\noindent For nonzero $f\in\mathbb{F}_q[x]$ let $f^{*}(x)=x^{\deg f}f(x^{-1})$ be its reciprocal, and call $f$ self-reciprocal if $\langle f^{*}\rangle=\langle f\rangle$; two factors $f,g$ form a reciprocal pair if $\langle g\rangle=\langle f^{*}\rangle$. 

\noindent Rearranging, if needed, to partition the set of $g_\omega$ into three parts, namely Self Reciprocal (in short SR), Reciprocal Pair (in short RP), Unpaired(in short U) as 
\begin{itemize}
    \item SR (or Self Reciprocal): $u\in\{1,\dots,s\}$, where $g_u$ is self-reciprocal, that is $\langle g_u^*\rangle = \langle g_u\rangle$
    \item RP (or Reciprocal Pair): $v\in\{s+1,\dots,t\}$, where $g_v,g_v^{*}$ form a reciprocal pair, both are distinct and divides $\prod(x^{m_i} - \lambda_i)$,
    \item U (or Unpaired): $p\in\{t+1,\dots,e\}$, where $g_p$ is unpaired, meaning $\langle g_p^*\rangle\ne\langle g_\omega\rangle$ for any $1\le\omega\le r$.
\end{itemize}

\noindent where ($r=s+2(t-s)+(e-t)$). Now, for $s+1\le v\le t$ and for $(t+1)\le p\le e,$ set  $F_v'=\mathbb{F}_q[x]/\langle g_v^{*}\rangle$,  
$F_p'=\mathbb{F}_q[x]/\langle g_p^{*}\rangle$ and 
$\epsilon_{v,i}'=1$ if and only if $g_v^{*}\mid x^{m_i}-\lambda_i$ (with $\epsilon_v'=\sum_i\epsilon_{v,i}'$). Then, the decomposition of $V$ and $V'$ are as follows: 

\begin{align}
V  & \overset{\pi}{\mathrel{\scalebox{1.5}[1]{$\cong$}}} \bigoplus_{u=1}^{s}\mathcal{G}_u\;\oplus\;
\bigoplus_{v=s+1}^{t}\!\bigl(\mathcal{G}_v\oplus \mathcal{G}_v'\bigr)\;\oplus\;
\bigoplus_{p=t+1}^{e}\mathcal{G}_p, \label{eq:V-decomp}\\
V' & \overset{\pi'}{\mathrel{\scalebox{1.5}[1]{$\cong$}}} \bigoplus_{u=1}^{s}\mathcal{G}_u\;\oplus\;
\bigoplus_{v=s+1}^{t}\!\bigl(\mathcal{H}_v\oplus \mathcal{H}_v'\bigr)\;\oplus\;
\bigoplus_{p=t+1}^{e}\mathcal{G}_p', \label{eq:Vp-decomp}
\end{align}
where

\begin{align}
\mathcal{G}_v&=(\epsilon_{v,1}F_v,\dots,\epsilon_{v,\ell}F_v),
&\quad
\mathcal{G}_v'&=(\epsilon_{v,1}'F_v',\dots,\epsilon_{v,\ell}'F_v'),
&\quad
\mathcal{G}_p'&=(\epsilon_{p,1}F_p',\dots,\epsilon_{p,\ell}F_p'), \nonumber \\
\mathcal{H}_v&=(\epsilon_{v,1}'F_v,\dots,\epsilon_{v,\ell}'F_v),
&\quad
\mathcal{H}_v'&=(\epsilon_{v,1}F_v',\dots,\epsilon_{v,\ell}F_v'). \label{eq:G-H-space-def}
\end{align}

\noindent Thus $\dim_{F_v}\mathcal{G}_v=\dim_{F_v'}\mathcal{H}_v'=\epsilon_v$ and
$\dim_{F_v'}\mathcal{G}_v'=\dim_{F_v}\mathcal{H}_v=\epsilon_v'$.

\noindent Accordingly, $a(x)\in V$ is written as
$A=(A_1,\dots,A_s,A_{s+1},A_{s+1}',\dots,A_t,A_t',A_{t+1},\dots,A_e),$ where for each $1 \leq i \leq \ell$ , $1 \leq u \leq s$, $s+1 \leq v \leq t $ and $t+1 \leq p \leq e,$ 
\begin{equation}
\label{eq:decomp_A}
\begin{aligned}
    A_u &= (A_{u,1},A_{u,2},\ldots,A_{u,\ell})\in \mathcal{G}_u, \qquad &A_{u,i} &= \epsilon_{u,i}a_i(x)+\langle g_u\rangle,\\
    A_v &= (A_{v,1},A_{v,2},\ldots,A_{v,\ell})\in \mathcal{G}_v,
    & A_{v,i} &= \epsilon_{v,i}a_i(x)+\langle g_v\rangle,\\
    A'_v &= (A'_{v,1},A'_{v,2},\ldots,A'_{v,\ell})\in \mathcal{G}'_v,
    & A'_{v,i} &= \epsilon'_{v,i}a_i(x)+\langle g_v^{*}\rangle,\\
    A_p &= (A_{p,1},A_{p,2},\ldots,A_{p,\ell})\in \mathcal{G}_p,
    & A_{p,i} &= \epsilon_{p,i}a_i(x)+\langle g_p\rangle.
\end{aligned}
\end{equation}
Likewise $b(x)\in V'$ is written as $B=(B_1,\dots,B_s,B_{s+1},B_{s+1}',\dots,B_t,B_t',B_{t+1},\dots,B_e)$, where for each for $1 \leq i \leq \ell$ , $1 \leq u \leq s$, $s+1 \leq v \leq t $ and $t+1 \leq p \leq e,$
\begin{equation}
\label{eq:decomp_B}
\begin{aligned}
    B_u &= (B_{u,1},B_{u,2},\ldots,B_{u,\ell})\in \mathcal{G}_u,
    \qquad &B_{u,i} &= \epsilon_{u,i}b_i(x)+\langle g_u\rangle,\\
    B_v &= (B_{v,1},B_{v,2},\ldots,B_{v,\ell})\in \mathcal{H}_v,
    &B_{v,i} &= \epsilon'_{v,i}b_i(x)+\langle g_v\rangle,\\
    B'_v &= (B'_{v,1},B'_{v,2},\ldots,B'_{v,\ell})\in \mathcal{H}'_v,
    &B'_{v,i} &= \epsilon_{v,i}b_i(x)+\langle g_v^{*}\rangle,\\
    B_p &= (B_{p,1},B_{p,2},\ldots,B_{p,\ell})\in \mathcal{G}'_p,
    &B_{p,i} &= \epsilon_{p,i}b_i(x)+\langle g_p^{*}\rangle.
\end{aligned}
\end{equation}
% For every constituent field \(F_\alpha\) and for every $\epsilon_{\alpha,i}$ occurring in the decomposition of \(V\) or \(V'\),
% for $h_\alpha(x)\in\delta_{\alpha,i}L_\alpha$,
% with the substitution evaluated in the field $M_\alpha$
when $\delta_{\alpha,i}=1$.
Let $(\delta_{\alpha,i} \, L_\alpha \,, \, \mu_{\alpha,i} \, M_\alpha)$ be one of the following pairs $(\epsilon_{u,i} F_u, \epsilon_{u,i} F_u) $, $( \epsilon_{v,i}^{'} \, F_v, \epsilon_{v,i}^{'} \, F_v^{'} \,)$, $ ( \epsilon_{v,i} \, F_v^{'}, \epsilon_{v,i} \, F_v \,) $, $ ( \epsilon_{p,i} \, F_p^{'} \, , \, \epsilon_{p,i} \, F_p )$. Define $\overline{\phantom{x} }: \delta_{\alpha,i} \, L_\alpha \; \rightarrow \; \mu_{\alpha,i} \, M_\alpha$ as
\[
\overline{h_\alpha(x)}
=
\begin{cases}
h_\alpha(\lambda_i^{-1}x^{m_i-1}), & \delta_{\alpha,i}=1,\\
0, & \delta_{\alpha,i}=0,
\end{cases}
\]
for all \(h(x)\in L_\alpha.\)

\noindent Accordingly, for
\[
B=(B_1,\ldots,B_s,B_{s+1},B'_{s+1},\ldots,B_t,B'_t,B_{t+1},\ldots,B_e)\in V',
\]
define
\[
\overline{B}
=
(\overline{B_1},\ldots,\overline{B_s},
 \overline{B'_{s+1}},\overline{B_{s+1}},
 \ldots,
 \overline{B'_t},\overline{B_t},
 \overline{B_{t+1}},\ldots,\overline{B_e})
 \in V,
\]
where for each for $1 \leq i \leq \ell$ , $1 \leq u \leq s$, $s+1 \leq v \leq t $ and $t+1 \leq p \leq e$
\begin{equation}
\begin{aligned}
    \overline{B}_u
    &= (\overline{B}_{u,1},\overline{B}_{u,2},\ldots,\overline{B}_{u,\ell})
    \in \mathcal{G}_u,
    \qquad
    &\overline{B}_{u,i}
    &= \epsilon_{u,i}\,\overline{b_i(x)}+\langle g_u\rangle,\\
    \overline{B}_v
    &= (\overline{B}_{v,1},\overline{B}_{v,2},\ldots,\overline{B}_{v,\ell})
    \in \mathcal{G}'_v,
    &
    \overline{B}_{v,i}
    &= \epsilon'_{v,i}\,\overline{b_i(x)}+\langle g_v^{*}\rangle,\\
    \overline{B}'_v
    &= (\overline{B}'_{v,1},\overline{B}'_{v,2},\ldots,\overline{B}'_{v,\ell})
    \in \mathcal{G}_v,
    &
    \overline{B}'_{v,i}
    &= \epsilon_{v,i}\,\overline{b_i(x)}+\langle g_v\rangle,\\
    \overline{B}_p
    &= (\overline{B}_{p,1},\overline{B}_{p,2},\ldots,\overline{B}_{p,\ell})
    \in \mathcal{G}_p,
    &
    \overline{B}_{p,i}
    &= \epsilon_{p,i}\,\overline{b_i(x)}+\langle g_p\rangle.
\end{aligned}
\end{equation}

In view of this, a $\Lambda$-multi-twisted code $\mathcal{C}$ of length $n$ over $\mathbb{F}_q$ can be uniquely expressed as 

\begin{equation}\label{eq:C_decomp_G_w}
\mathcal{C}=\bigl(\bigoplus_{u}\mathcal{C}_u\bigr)\oplus\bigl(\bigoplus_{v}(\mathcal{C}_v\oplus \mathcal{C}_v')\bigr)\oplus\bigl(\bigoplus_{p}\mathcal{C}_p\bigr)~, ~~ \text{where }~~ \mathcal{C}_u\subseteq \mathcal{G}_u, \; \mathcal{C}_v\subseteq \mathcal{G}_v ,\; \mathcal{C}_v'\subseteq \mathcal{G}_v',\; \mathcal{C}_p\subseteq \mathcal{G}_p
\end{equation}

\noindent Observe that if for some $\alpha$ and $i$,
$\epsilon_{\alpha,i}=1$, then $x^{m_i}=\lambda_i$ in $F_\alpha$,
which implies that
\[
\lambda_i\frac{x^m-1}{x^{m_i}-\lambda_i}
=
\frac{m}{m_i}
\quad\text{in }F_\alpha.
\]
Therefore, the sesquilinear form corresponding to $(\cdot,\cdot)$
is the map $[\cdot,\cdot]$ from
{ \[
\left\{
\left(\bigoplus_{u=1}^{s}\mathcal G_u\right)
\oplus
\left(\bigoplus_{v=s+1}^{t}(\mathcal G_v\oplus\mathcal G'_v)\right)
\oplus
\left(\bigoplus_{p=t+1}^{e}\mathcal G_p\right)
\right\}
\times
\left\{
\left(\bigoplus_{u=1}^{s}\mathcal G_u\right)
\oplus
\left(\bigoplus_{v=s+1}^{t}(\mathcal H_v\oplus\mathcal H'_v)\right)
\oplus
\left(\bigoplus_{p=t+1}^{e}\mathcal G'_p\right)
\right\}
\]}
into
\[
\left(\bigoplus_{u=1}^{s}F_u\right)
\oplus
\left(\bigoplus_{v=s+1}^{t}(F_v\oplus F'_v)\right)
\oplus
\left(\bigoplus_{p=t+1}^{e}F_p\right),
\]
is given by
\begin{equation}
\label{eq:sesquilinear}
\begin{aligned}
[A,B]
=
\Big(
&
\sum_{i=1}^{\ell}\frac{m}{m_i}\epsilon_{1,i}
A_{1,i}\overline{B_{1,i}},
\sum_{i=1}^{\ell}\frac{m}{m_i}\epsilon_{2,i}
A_{2,i}\overline{B_{2,i}},
\ldots,
\sum_{i=1}^{\ell}\frac{m}{m_i}\epsilon_{s,i}
A_{s,i}\overline{B_{s,i}},
\\[1ex]
&
\sum_{i=1}^{\ell}\frac{m}{m_i}\epsilon_{s+1,i}
A_{s+1,i}\overline{B'_{s+1,i}},
\sum_{i=1}^{\ell}\frac{m}{m_i}\epsilon'_{s+1,i}
A'_{s+1,i}\overline{B_{s+1,i}},
\ldots,
\\[1ex]
&
\sum_{i=1}^{\ell}\frac{m}{m_i}\epsilon_{t,i}
A_{t,i}\overline{B'_{t,i}},
\sum_{i=1}^{\ell}\frac{m}{m_i}\epsilon'_{t,i}
A'_{t,i}\overline{B_{t,i}},
\\[1ex]
&
\sum_{i=1}^{\ell}\frac{m}{m_i}\epsilon_{t+1,i}
A_{t+1,i}\overline{B_{t+1,i}},
\sum_{i=1}^{\ell}\frac{m}{m_i}\epsilon_{t+2,i}
A_{t+2,i}\overline{B_{t+2,i}},
\ldots,
\sum_{i=1}^{\ell}\frac{m}{m_i}\epsilon_{e,i}
A_{e,i}\overline{B_{e,i}}
\Big).
\end{aligned}
\end{equation}
for each $A \in V$ and $B \in V^{'}$. 

\noindent Furthermore, with respect to the sesquilinear form defined by \eqref{eq:sesquilinear}, it is easy to see that the dual code $\mathcal{C}^{\perp_E}$ of $\mathcal{C}$ is given by
\begin{equation}\label{eq:eucdual}
\mathcal{C}^{\perp_E}\cong
\bigoplus_{u=1}^{s}\mathcal{C}_u^{\perp}
\;\oplus\;
\bigoplus_{v=s+1}^{t}\bigl((\mathcal{C}_v')^{\perp}\oplus \mathcal{C}_v^{\perp}\bigr)
\;\oplus\;
\bigoplus_{p=t+1}^{e}\mathcal{C}_p^{\perp},
\end{equation}

where the symbol $\perp$ denotes the orthogonal complement in the second argument of the appropriate restriction of $[\cdot,\cdot]$. Explicitly, for (SR), $\mathcal C_u^\perp\subseteq\mathcal G_u$ is defined using $[\cdot,\cdot]\!\restriction_{\mathcal G_u\times\mathcal G_u}$; for (RP), $(\mathcal C_v')^\perp\subseteq\mathcal H_v$ is defined using $[\cdot,\cdot]\!\restriction_{\mathcal G_v'\times\mathcal H_v}$, and $\mathcal C_v^\perp\subseteq\mathcal H_v'$ is defined using $[\cdot,\cdot]\!\restriction_{\mathcal G_v\times\mathcal H_v'}$; and for (U), $\mathcal C_p^\perp\subseteq\mathcal G_p'$ is defined using $[\cdot,\cdot]\!\restriction_{\mathcal G_p\times\mathcal G_p'}$. For $s+1\le v\le t$ set $\mathcal{K}_v=\mathcal{G}_v\cap \mathcal{H}_v$, $\mathcal{K}_v'=\mathcal{G}_v'\cap \mathcal{H}_v'$, and
$\kappa_v:=\sum_{i=1}^{\ell}\epsilon_{v,i}\,\epsilon_{v,i}'$ , $\dim_{F_v}\mathcal{K}_v=\dim_{F_v'}\mathcal{K}_v'=\kappa_v.$

\begin{example}
Take $q=5$, $\ell=2$, $m_1=m_2=1$, $\Lambda=(2,2)$, and
\[
V=\frac{\mathbb F_5[x]}{\langle x-2\rangle}\times\frac{\mathbb F_5[x]}{\langle x-2\rangle}\cong\mathbb F_5^2.
\]
Let $\mathcal C=\operatorname{Span}_{\mathbb F_5}\{(1,2)\}$. Since $T_\Lambda(1,2)=(2,4)=2(1,2)$, the code $\mathcal C$ is a $\Lambda$-MT code. Moreover, $\langle(1,2),(1,2)\rangle_E=1+2^2=0$ in $\mathbb F_5$, so $\mathcal C\subseteq\mathcal C^{\perp_E}$. Since both spaces have dimension one, $\mathcal C=\mathcal C^{\perp_E}$. On the other hand, the only irreducible factor occurring in the defining polynomials of $V$ is $g_p(x)=x-2$, while $g_p^*(x)=1-2x=3(x-3),$ and hence $\langle g_p^*(x)\rangle=\langle x-3\rangle$. Since $x-3$ does not occur among the defining factors of $V$, the factor $g_p$ is unpaired. Its unique constituent is
\[
\mathcal C_p=\operatorname{Span}_{\mathbb F_5}\{(1,2)\}\neq\{0\}.
\]
Thus $\mathcal C$ is Euclidean self-dual, and hence self-orthogonal, although it has a nonzero constituent corresponding to factor $(x-2)$. $\qed$
\end{example}
\noindent Since the above example contradicts the assertions of \cite[Prop.~4.1]{SharmaChauhanSingh}, we have the following remark.
\begin{remark}
\label{rem:scs-prop41-limitation}
The constituentwise characterization of Euclidean self-duality and self-orthogonality given in \cite[Prop.~4.1]{SharmaChauhanSingh} does not hold for an arbitrary twist vector $\Lambda$. In particular, Euclidean self-duality does not, in general, exclude an unpaired constituent, and Euclidean self-orthogonality does not force every unpaired constituent to be zero.
\end{remark}

\begin{example}\label{ex:distinct-defining-polynomials}
The preceding failure is not restricted to the case in which the defining polynomials are equal. Let $q=5$, $\ell=2$, $(m_1,m_2)=(1,3)$ and $\Lambda=(2,3)$. Then
\[
V=\frac{\mathbb F_5[x]}{\langle x-2\rangle}\times\frac{\mathbb F_5[x]}{\langle x^3-3\rangle},
\]
where the two defining polynomials are distinct. Over $\mathbb F_5$, $x^3-3=(x-2)(x^2+2x+4),$ and hence $g_p(x)=x-2$ occurs in both defining polynomials. Its reciprocal satisfies $g_p^*(x)=1-2x=3(x-3).$ Since $x-3$ divides neither $x-2$ nor $x^3-3$, the factor $g_p$ is unpaired.

\noindent Let $\mathcal C=\operatorname{Span}_{\mathbb F_5}\{(2;4,2,1)\}\subseteq\mathbb F_5^4.$ We have $T_\Lambda(2;4,2,1) = (4;3,4,2) = 2(2;4,2,1) (mod \, 5),$
and therefore $\mathcal C$ is a $\Lambda$-MT code. Moreover, $\langle(2;4,2,1),(2;4,2,1)\rangle_E
=2^2+4^2+2^2+1^2=25=0$ in $\mathbb F_5$. Hence $\mathcal C\subseteq\mathcal C^{\perp_E}$.

\noindent To determine its constituents, the generator $(2;4,2,1)$ corresponds in $V$ to $c(x)=(2,x^2+2x+4).$ For the factor $g_p(x)=x-2$, reduction modulo $x-2$ gives
\[
2+(x-2)=2+(x-2),\qquad
x^2+2x+4+(x-2)=2+(x-2),
\]
so the corresponding constituent is $\mathcal C_p=\operatorname{Span}_{\mathbb F_5}\{(2,2)\}\neq\{0\}.$
On the other hand, $x^2+2x+4\equiv0\pmod{x^2+2x+4},$
and the first block has no component corresponding to $x^2+2x+4$; hence the constituent associated with this factor is zero. Thus $\mathcal C$ is a Euclidean self-orthogonal $\Lambda$-MT code having a nonzero constituent corresponding to the unpaired factor $x-2$, even though the defining polynomials $x-2$ and $x^3-3$ are distinct. $\qed$
\end{example}

We now identify the part of \cite[Prop.~4.1]{SharmaChauhanSingh} that remains valid. Let $g_u$ be a self-reciprocal factor. Since $\langle g_u^*\rangle=\langle g_u\rangle$ and
$(x^{m_i}-\lambda_i)^* = -\lambda_i(x^{m_i}-\lambda_i^{-1}),$ we have
\[
g_u\mid x^{m_i}-\lambda_i
\quad\Longleftrightarrow\quad
g_u\mid x^{m_i}-\lambda_i^{-1}
\qquad(1\le i\le\ell).
\]
Whenever these divisibilities hold, $g_u$ divides the difference $\lambda_i^{-1}-\lambda_i$. Since $g_u$ is nonconstant, this implies $\lambda_i=\lambda_i^{-1}$. Thus the defining polynomials of $V$ and $V'$ coincide at every index $i$ for which $\epsilon_{u,i}=1$. A vector in $\mathbb F_q^n$ is represented in $V$ and $V'$ using the same polynomials $a_i(x)$ of degree less than $m_i$. Since $g_u$ occurs at the same indices in both decompositions, \eqref{eq:decomp_A} and \eqref{eq:decomp_B} give the same expression for the constituent corresponding to the self-reciprocal factor $g_u$:
\[
\bigl(
\epsilon_{u,1}a_1(x)+\langle g_u\rangle,\ldots,
\epsilon_{u,\ell}a_\ell(x)+\langle g_u\rangle
\bigr).
\]
It follows that the projection of $\mathcal C$, after identification with its polynomial representation in $V'$, onto $\mathcal G_u$ is exactly $\mathcal C_u$. By \eqref{eq:eucdual}, the corresponding projection of $\mathcal C^{\perp_E}$ is $\mathcal C_u^\perp$. Consequently,
\[
\mathcal C\subseteq\mathcal C^{\perp_E}
\ \Longrightarrow\
\mathcal C_u\subseteq\mathcal C_u^\perp,
\qquad
\mathcal C=\mathcal C^{\perp_E}
\ \Longrightarrow\
\mathcal C_u=\mathcal C_u^\perp.
\]
Thus the conditions in \cite[Prop.~4.1]{SharmaChauhanSingh} corresponding to self-reciprocal factors remain valid. Next consider the following example

\begin{example}\label{ex:reciprocal-pair-counterexample}
Let $q=5$, $\ell=4$, $m_1=m_2=m_3=m_4=1$ and $\Lambda=(2,2,3,3)$. Then
\[
V=\frac{\mathbb F_5[x]}{\langle x-2\rangle}\times\frac{\mathbb F_5[x]}{\langle x-2\rangle}\times\frac{\mathbb F_5[x]}{\langle x-3\rangle}\times\frac{\mathbb F_5[x]}{\langle x-3\rangle}.
\]
Let $g_v(x)=x-2$. Since $g_v^*(x)=1-2x=3(x-3),$ the polynomials $g_v(x)=x-2$ and $g_v^*(x)\sim x-3$ form a reciprocal pair. Thus there are no unpaired factors. In the notation of \cite{SharmaChauhanSingh},
\[
(\epsilon_{v,1},\epsilon_{v,2},\epsilon_{v,3},\epsilon_{v,4})=(1,1,0,0),\qquad
(\epsilon'_{v,1},\epsilon'_{v,2},\epsilon'_{v,3},\epsilon'_{v,4})=(0,0,1,1).
\]
Since $F_v=F_v'=\mathbb F_5$, it follows that
\[
\mathcal{G}_v=(\mathbb F_5,\mathbb F_5,0,0),\qquad \mathcal{G}_v'=(0,0,\mathbb F_5,\mathbb F_5), \qquad \text{ and } \qquad
\mathcal{H}_v=(0,0,\mathbb F_5,\mathbb F_5),\qquad \mathcal{H}_v'=(\mathbb F_5,\mathbb F_5,0,0).
\]
In particular,
\[
\mathcal{K}_v=\mathcal{G}_v\cap \mathcal{H}_v=\{0\},\qquad \mathcal{K}_v'=\mathcal{G}_v'\cap \mathcal{H}_v'=\{0\}.
\]

\noindent Consider the $\Lambda$-MT code
\[
\mathcal C=\operatorname{Span}_{\mathbb F_5}\{(1,2,0,0),(0,0,1,2)\}.
\]
Indeed,
\[
T_\Lambda(1,2,0,0)=2(1,2,0,0),\qquad
T_\Lambda(0,0,1,2)=3(0,0,1,2),
\]
so $\mathcal C$ is invariant under $T_\Lambda$. Moreover,
\[
(1,2,0,0)\cdot(1,2,0,0)=1+2^2=0,\qquad
(0,0,1,2)\cdot(0,0,1,2)=1+2^2=0,
\]
and the two generators are mutually orthogonal. Hence $\mathcal C\subseteq\mathcal C^{\perp_E}$. Since $\dim_{\mathbb F_5}\mathcal C=2=\frac{4}{2}$, we have $\mathcal C=\mathcal C^{\perp_E}.$ 
With respect to the decomposition of $V$, the two constituents are
\[
\mathcal C_v=\operatorname{Span}_{\mathbb F_5}\{(1,2,0,0)\}\subseteq \mathcal{G}_v,\qquad
\mathcal C_v'=\operatorname{Span}_{\mathbb F_5}\{(0,0,1,2)\}\subseteq \mathcal{G}_v'.
\]
Since $m_i=1$ for all $i$, the forms defining the reciprocal-pair dual constituents differ from the ordinary dot product only by the common nonzero scalar $m/m_i=4$. Therefore
\[
(\mathcal C_v')^\perp=\operatorname{Span}_{\mathbb F_5}\{(0,0,1,2)\}\subseteq \mathcal{H}_v,
\qquad
\mathcal C_v^\perp=\operatorname{Span}_{\mathbb F_5}\{(1,2,0,0)\}\subseteq \mathcal{H}_v'.
\]
Consequently,
\[
\mathcal C_v\not\subseteq(\mathcal C_v')^\perp,\qquad
\mathcal C_v'\not\subseteq\mathcal C_v^\perp,
\]
although $\mathcal C=\mathcal C^{\perp_E}$. Thus the reciprocal-pair conditions cannot, in general, be obtained by directly comparing the constituents in the decompositions of $V$ and $V'$. $\qed$
\end{example}

Let $\{g_v,g_v^*\}$ be a reciprocal pair occurring among the factors of defining polynomials of $V$. The inclusions $(\mathcal C_v')^\perp\subseteq \mathcal{H}_v$ and $\mathcal C_v^\perp\subseteq \mathcal{H}_v'$ for constituents of the Euclidean dual obtained in \cite{SharmaChauhanSingh} remains valid. Hence the reciprocal-pair constituent $\mathcal C_v\oplus\mathcal C_v'$ determines the dual constituents $(\mathcal C_v')^\perp\oplus\mathcal C_v^\perp$ in the $\mathcal{H}_v \oplus \mathcal{H'}_v$ sector of $V'$. This part of the argument is unaffected by the preceding counterexample. However, in general $\mathcal{G}_v$ need not coincide with $\mathcal{H}_v$ and $\mathcal{G}_v'$ need not coincide with $\mathcal{H}_v'$ (for definitions of spaces see \eqref{eq:G-H-space-def}). Therefore one cannot directly conclude from $\mathcal C\subseteq\mathcal C^{\perp_E}$ that $\mathcal C_v$ and $\mathcal C_v'$ satisfy the componentwise inclusions stated in \cite[Prop.~4.1]{SharmaChauhanSingh}. To obtain the correct condition, the constituent $\mathcal C_v\subseteq\mathcal G_v$ must first be interpreted in the common coefficient space $\mathbb F_q^n$, then transferred to $V'$, and finally projected onto the constituent spaces of $V'$. We formalize this procedure next.

Let $\varphi:\mathbb F_q^n\longrightarrow V$ be the $\mathbb F_q$-linear isomorphism defined in \eqref{eq:crt_iso}, and let $\varphi':\mathbb F_q^n\longrightarrow V'$ be the corresponding isomorphism for the $V'$. Thus, if
\[
\mathbf{\bar{a}}=(a_{1,0},\ldots,a_{1,m_1-1};\ldots;
a_{\ell,0},\ldots,a_{\ell,m_\ell-1})\in\mathbb F_q^n, \qquad \text{and} \qquad
 a_i(x)=\sum_{j=0}^{m_i-1}a_{i,j}x^j \;\; \text{ for } 1 \leq i \leq \ell
 \]
then
\[
\varphi(\mathbf{\bar{a}})=(a_1(x),\ldots,a_\ell(x))\in V,\qquad
\varphi'(\mathbf{\bar{a}})=(a_1(x),\ldots,a_\ell(x))\in V'.
\]

\noindent The map $\varphi' \circ \varphi^{-1}: V \longrightarrow V'$ is an $\mathbb F_q$-linear isomorphism; however, in general, it is not an $\mathbb F_q[x]$-module homomorphism. Consequently, an element
belonging to a single summand in the decomposition of $V$ given by \eqref{eq:V-decomp} may correspond to an element having
nonzero components in several summands of $V'$ under \eqref{eq:Vp-decomp}. Therefore, the constituents of $\mathcal C$ and $\mathcal C^{\perp_E}$ cannot, in general,
be compared directly to characterize Euclidean self-orthogonality or self-duality, as in \cite[Prop.~4.1]{SharmaChauhanSingh}.
To obtain the improved characterization, we must determine how each constituent of $\mathcal C$ contributes to the
constituents in the decomposition of $V'$.

Let $\pi : V \rightarrow \left(\bigoplus_{u=1}^{s}\mathcal{G}_u\right) \oplus \left(\bigoplus_{v=s+1}^{t}(\mathcal{G}_v\oplus \mathcal{G}_v')\right) \oplus \left(\bigoplus_{p=t+1}^{e}\mathcal{G}_p\right)$ and $\pi ' : V' \rightarrow \left(\bigoplus_{u=1}^{s}\mathcal{G}_u\right) \oplus \left(\bigoplus_{v=s+1}^{t}(\mathcal{H}_v\oplus \mathcal{H}_v')\right) \oplus \left(\bigoplus_{p=t+1}^{e}\mathcal{G}_p'\right)$ be the ring isomorphisms defined similarly as in \eqref{eq:V_mapsto_Gw}. Let us denote
\begin{equation}\label{eq:pi_V}
    \pi (V)=
    \left(\bigoplus_{u=1}^{s}\mathcal{G}_u\right)
    \oplus
    \left(\bigoplus_{v=s+1}^{t}(\mathcal{G}_v\oplus \mathcal{G}_v')\right)
    \oplus \left(\bigoplus_{p=t+1}^{e}\mathcal{G}_p\right) 
\end{equation}
where for compact notation, we denote $\mathcal{G}_u = \mathscr{G}_u$ for $1 \leq u \leq s$ and
\begin{equation}\label{eq:pi_V_dash}
    \pi'( V')=
    \left(\bigoplus_{u=1}^{s}\mathcal{G}_u\right)
    \oplus
    \left(\bigoplus_{v=s+1}^{t}(\mathcal{H}_v\oplus \mathcal{H}_v')\right)
    \oplus
    \left(\bigoplus_{p=t+1}^{e}\mathcal{G}_p'\right)
\end{equation}
The constituent of $\mathcal C$ and its Euclidean dual are obtained by applying the isomorphisms $\pi$ and $\pi'$ to their polynomial representations $\varphi(\mathcal C)\subseteq V$ and $\varphi'(\mathcal C^{\perp_E})\subseteq V'$, respectively. We retain the explicit notation $\pi(\varphi(\mathcal C))$ and $\pi'(\varphi'(\mathcal C^{\perp_E}))$ for these decompositions and write
\begin{equation}\label{eq:pi_C_notation}
    \pi(\varphi (\mathcal{C}))=
    \left(\bigoplus_{u=1}^{s}\mathcal{C}_u\right)
    \oplus
    \left(\bigoplus_{v=s+1}^{t}(\mathcal{C}_v\oplus \mathcal{C}_v')\right)
    \oplus
    \left(\bigoplus_{p=t+1}^{e}\mathcal{C}_p\right)
\end{equation}
and
\begin{equation}\label{eq:eucdual_notation}
\pi'(\varphi'(\mathcal{C}^{\perp_E})) =
\bigoplus_{u=1}^{s}\mathcal{C}_u^{\perp}
\;\oplus\;
\bigoplus_{v=s+1}^{t}\bigl((\mathcal{C}_v')^{\perp}\oplus \mathcal{C}_v^{\perp}\bigr)
\;\oplus\;
\bigoplus_{p=t+1}^{e}\mathcal{C}_p^{\perp},
\end{equation}

For $1\le u\le s$, $s+1\le v\le t$ and $t+1\le p\le e$, let
\begin{equation}\label{eq:iota_map}
\begin{aligned}
\iota_{\mathcal G_u}&:\mathcal G_u\longrightarrow\pi(V),
&\qquad
\iota_{\mathcal G_v}&:\mathcal G_v\longrightarrow\pi(V),\\
\iota_{\mathcal G_v'}&:\mathcal G_v'\longrightarrow\pi(V),
&\qquad
\iota_{\mathcal G_p}&:\mathcal G_p\longrightarrow\pi(V)
\end{aligned}
\end{equation}
be the canonical embedding of the summands in \eqref{eq:pi_V}, and let

\begin{equation}\label{eq:constituent-projections}
\begin{aligned}
P_{\mathcal G_u}'&:\pi'(V')\longrightarrow\mathcal G_u,
&\qquad
P_{\mathcal H_v}'&:\pi'(V')\longrightarrow\mathcal H_v,\\
P_{\mathcal H_v'}'&:\pi'(V')\longrightarrow\mathcal H_v',
&\qquad
P_{\mathcal G_p'}'&:\pi'(V')\longrightarrow\mathcal G_p'
\end{aligned}
\end{equation}
be the canonical projections onto the indicated summands of \eqref{eq:pi_V_dash}. We attach a prime to each projection symbol to indicate that its domain is $\pi'(V')$, while retaining the previously defined labels of constituent spaces in \eqref{eq:pi_V_dash} in the subscript. For example, $P_{\mathcal H_v}'$ and $P_{\mathcal H_v'}'$ have the same domain $\pi'(V')$, but project onto $\mathcal H_v$ and $\mathcal H_v'$, corresponding to the factors $g_v$ and $g_v^*$, respectively.

\noindent For the compactness of the notation, let us have the following
\begin{equation}
\label{eq:compact_V_V'_C_C'}
\pi(V) = \bigoplus\limits_{\omega =1}^r \mathscr{G}_\omega \qquad 
\pi'(V') = \bigoplus\limits_{\Omega =1}^r \mathscr{H}_\Omega \qquad
\pi(\varphi(C)) = \bigoplus\limits_{\omega =1}^r \mathscr{C}_\omega \qquad
\pi'(\varphi'(C^{\perp_E})) = \bigoplus\limits_{\Omega =1}^r \mathscr{D}_\Omega
\end{equation}

\noindent where $\mathscr G_\omega$ be summand $\mathcal G_u$, $\mathcal G_v$, $\mathcal G_v'$ or $\mathcal G_p$ of $\pi(V)$, and $\mathscr H_\Omega$ be summand $\mathcal G_u$, $\mathcal H_v$, $\mathcal H_v'$ or $\mathcal G_p'$ of $\pi'(V')$. Define the $\mathbb F_q$-linear map

\begin{equation}\label{eq:constituent-transfer-map}
\Psi_{\mathscr G_\omega,\mathscr H_\Omega}
:=
P_{\mathscr H} '\circ\pi'\circ\varphi'\circ\varphi^{-1}
\circ\pi^{-1}\circ\iota_{\mathscr G_\omega}
:
\mathscr G_\omega \longrightarrow\mathscr H_\Omega.
\end{equation}

\noindent For example, when $s+1\le v,w\le t$,
\begin{equation}
\label{eq:Psi_map_example}
\Psi_{\mathcal G_v',\mathcal H_w}
=
P_{\mathcal H_w}'\circ\pi'\circ\varphi'\circ\varphi^{-1}
\circ\pi^{-1}\circ\iota_{\mathcal G_v'}
:
\mathcal G_v'\longrightarrow\mathcal H_w.
\end{equation}

\begin{figure}[ht]
\centering
\begin{tikzcd}[row sep=1.2cm, column sep=1.8cm]
\mathscr G_\omega
  \arrow[r, hook, "\iota_{\mathscr G_\omega}"]
  \arrow[dd, dashed, "\Psi_{\mathscr{G}_\omega,\mathcal H_\Omega}"']
& \pi(V) \arrow[r, "\pi^{-1}"]
& V \arrow[d, "\varphi^{-1}"] \\
& & \mathbb F_q^{\,n} \arrow[d, "\varphi'"] \\
\mathscr H_\Omega
& \pi'(V') \arrow[l, two heads, "P_{\mathscr H_\Omega}'"]
& V' \arrow[l, "\pi'"]
\end{tikzcd}
\caption{Construction of $\Psi_{\mathscr G_\omega,\mathscr H_\Omega}$ through
the common coefficient space $\mathbb F_q^n$.
The diagram commutes as a diagram of $\mathbb F_q$-vector spaces.}
\label{fig:constituent-transfer-map}
\end{figure}
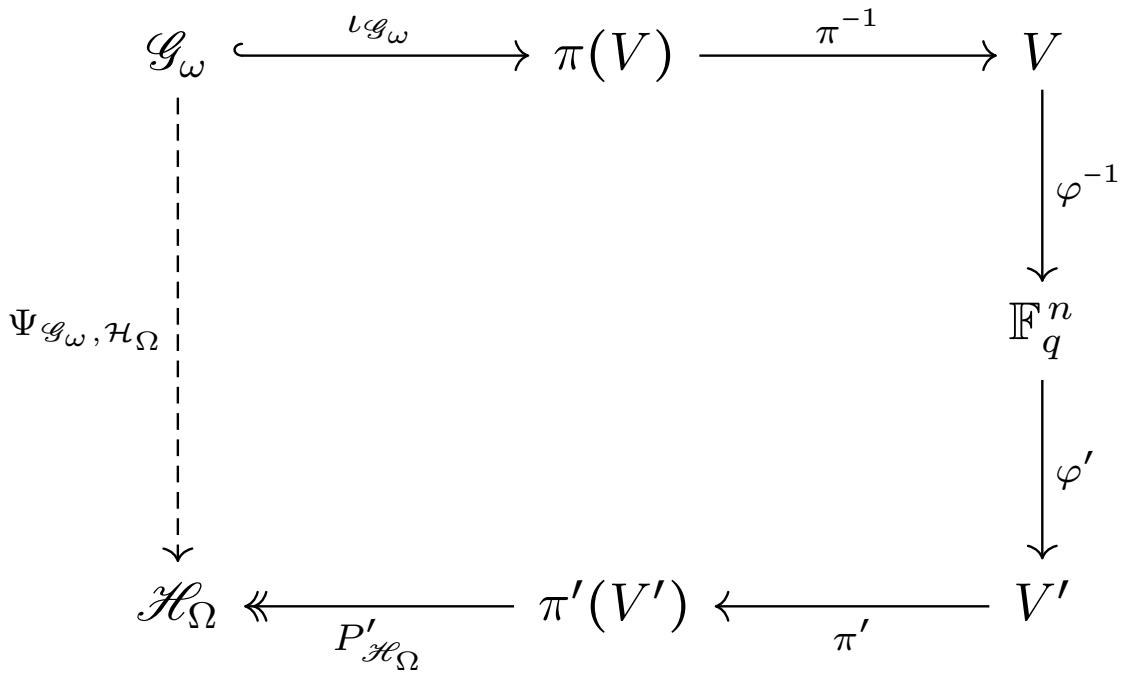

\noindent Thus, for instance, the image of $\mathcal C_v'\subseteq\mathcal G_v'$ in $\mathcal H_w$ is written as $\Psi_{\mathcal G_v',\mathcal H_w}(\mathcal C_v')$. In general, $\Psi_{\mathscr G,\mathscr H}$ is only $\mathbb F_q$-linear, and its image need not be linear over the extension field associated with $\mathscr H$. The map $\Psi_{\mathscr G_\omega,\mathscr H_\Omega}$ equips us to compare each constituent of $\mathcal C$ with the appropriate constituent of its Euclidean dual to obtain the following correction to the characterization of Euclidean self-orthogonality and self-duality in \cite[Prop.~4.1]{SharmaChauhanSingh}.

\begin{remark}\label{rem:constituent-map-notation}
Recall from $\eqref{eq:Vp-decomp}$ and $\eqref{eq:V-decomp}$, $r=e+t-s$. For $1\leq\omega,\Omega\leq r$, the symbols
$\mathscr G_\omega$ and $\mathscr H_\Omega$ denote the $\omega$-th
and $\Omega$-th summands of \eqref{eq:pi_V} and
\eqref{eq:pi_V_dash}, respectively, in the displayed order,
with the two members of each pair, from $s+1 \leq v \leq t$, indexed separately.
Similarly, $\mathscr C_\omega\subseteq\mathscr G_\omega$ and
$\mathscr D_\Omega\subseteq\mathscr H_\Omega$ denote the corresponding
constituents in \eqref{eq:pi_C_notation} and
\eqref{eq:eucdual_notation}, respectively.
The indices $\omega$ and $\Omega$ are chosen independently
in \eqref{eq:constituent-transfer-map}.
\end{remark}

\begin{remark}
\label{rem:reason_for_proof_II}
Some of the results in this section follow directly from the preceding constructions and established identities. Nevertheless, we include their proofs for completeness and to make the role of the constituent maps in obtaining the stated conclusions explicit.
\end{remark}

\begin{theorem}\label{thm:corrected-euclidean-criterion}
Let $\mathcal C\subseteq\mathbb F_q^n$ be a $\Lambda$-multi-twisted code with constituents $\mathcal C_u\subseteq\mathcal G_u$, $\mathcal C_v\subseteq\mathcal G_v$, $\mathcal C_v'\subseteq\mathcal G_v'$ and $\mathcal C_p\subseteq\mathcal G_p$, where $1\le u\le s$, $s+1\le v\le t$ and $t+1\le p\le e$. With the notation of Remark~\ref{rem:constituent-map-notation}, $\mathcal C$ is Euclidean self-orthogonal if and only if, for every $1 \leq \omega \leq r$, the following inclusions hold:
\begin{equation}
\label{eq:corrected-euclidean-inclusions}
\begin{aligned}
\Psi_{\mathscr G_\omega,\mathcal G_u}(\mathscr C_\omega)
&\subseteq\mathcal C_u^\perp,
&&1\le u\le s,\\
\Psi_{\mathscr G_\omega,\mathcal H_v}(\mathscr C_\omega)
&\subseteq(\mathcal C_v')^\perp,
&&s+1\le v\le t,\\
\Psi_{\mathscr G_\omega,\mathcal H_v'}(\mathscr C_\omega)
&\subseteq\mathcal C_v^\perp,
&&s+1\le v\le t,\\
\Psi_{\mathscr G_\omega,\mathcal G_p'}(\mathscr C_\omega)
&\subseteq\mathcal C_p^\perp,
&&t+1\le p\le e.
\end{aligned}
\end{equation}
Furthermore, $\mathcal C$ is Euclidean self-dual if and only if the inclusions in \eqref{eq:corrected-euclidean-inclusions} hold and $\dim_{\mathbb F_q}\mathcal C=n/2$.
\end{theorem}

\begin{proof}
Suppose first that $\mathcal C\subseteq\mathcal C^{\perp_E}$. Fix a $\omega \in \{1, \cdots , r\}$ and let $A\in \mathscr C_\omega$. Since the decomposition of $\mathcal C$ in \eqref{eq:C_decomp_G_w} is a direct sum, we have
\[
\iota_{\mathscr G_\omega}(A) \in \pi(\varphi(\mathcal C)),
\qquad
\pi^{-1}\!\left(\iota_{\mathscr G_\omega}(A)\right)\in\varphi(\mathcal C).
\]
Consequently,
\[
\bar c
:=
\varphi^{-1}\!\left(
\pi^{-1}\!\left(\iota_{\mathscr G_\omega}(A)\right)
\right)
\in\mathcal C
\subseteq\mathcal C^{\perp_E}.
\]
It follows that $\pi'(\varphi'(\bar c))\in\pi'(\varphi'(\mathcal C^{\perp_E}))$. For every summand $\mathscr H_\Omega$ in decomposition $\pi'(V')$ in \eqref{eq:compact_V_V'_C_C'}, the definition of $\Psi_{\mathscr G_\omega,\mathscr H_\Omega}$ therefore gives
\[
\begin{aligned}
\Psi_{\mathscr G_\omega,\mathscr H_\Omega}(A)
&=
P_{\mathscr H_\Omega}'\!\left(\pi'(\varphi'(\bar c))\right)~\in~
P_{\mathscr H_\Omega}'\!\left(
\pi'(\varphi'(\mathcal C^{\perp_E}))
\right).
\end{aligned}
\]
By \eqref{eq:eucdual_notation}, the space on the right is precisely the constituent of $\mathcal C^{\perp_E}$ corresponding to the summand $\mathscr H_\Omega$. since $A\in\mathscr C_\omega$ is arbitrary, taking $\mathscr H_\Omega=\mathcal G_u$, $\mathcal H_v$, $\mathcal H_v'$ and $\mathcal G_p'$ gives, respectively, the four inclusions in \eqref{eq:corrected-euclidean-inclusions}.

Conversely, suppose that \eqref{eq:corrected-euclidean-inclusions} holds for every $1 \leq \omega \leq r$. For any $\bar c\in\mathcal C$ image $\pi(\varphi(\bar c))$ can be expressed as
\[
\begin{aligned}
\pi(\varphi(\bar c))
={}&
\sum_{u=1}^{s}\iota_{\mathcal G_u}(A_u)
+\sum_{v=s+1}^{t}
\left(
\iota_{\mathcal G_v}(A_v)
+\iota_{\mathcal G_v'}(A_v')
\right)
+\sum_{p=t+1}^{e}\iota_{\mathcal G_p}(A_p),
\end{aligned}
\]
where $A_u\in\mathcal C_u$, $A_v\in\mathcal C_v$, $A_v'\in\mathcal C_v'$ and $A_p\in\mathcal C_p$. Following the notation described in eq~\eqref{eq:compact_V_V'_C_C'} and in Remark~\eqref{rem:constituent-map-notation}, for any $1 \leq \Omega \leq r$, applying the $\mathbb F_q$-linear map $P_{\mathscr H_\Omega}'\circ\pi'\circ\varphi'\circ\varphi^{-1}\circ\pi^{-1}$ to this equality yields
\[
\begin{aligned}
P_{\mathscr H_\Omega}'\!\left(\pi'(\varphi'(\bar c))\right)
={}&
\sum_{u=1}^{s}\Psi_{\mathcal G_u,\mathscr H_\Omega}(A_u)~+~\sum_{v=s+1}^{t}
\left(
\Psi_{\mathcal G_v,\mathscr H_\Omega}(A_v)
+\Psi_{\mathcal G_v',\mathscr H_\Omega}(A_v')
\right)~+~\sum_{p=t+1}^{e}\Psi_{\mathcal G_p,\mathscr H_\Omega}(A_p).
\end{aligned}
\]
By the assumed inclusions and the $\mathbb F_q$ linearity of the constituent of $\mathcal C^{\perp_E}$, that is $\mathscr D_\Omega$, we have
\[
P_{\mathscr H_\Omega}'\!\left(\pi'(\varphi'(\bar c))\right)
\in
P_{\mathscr H_\Omega}'\!\left(
\pi'(\varphi'(\mathcal C^{\perp_E}))
\right)=\mathscr D_\Omega.
\]
Since $\pi'(\varphi'(\mathcal{C}^{\perp_E}) = \bigoplus\limits_\Omega \mathscr D_\Omega$, it follows that $\pi'(\varphi'(\bar c)) \in \pi'(\varphi'(\mathcal C^{\perp_E})).$ Further using injectivity of $\pi'$ and $\varphi'$, we obtain $\bar c\in\mathcal C^{\perp_E}$. As $\bar c\in\mathcal C$ was arbitrary, this proves $\mathcal C\subseteq\mathcal C^{\perp_E}$.

\noindent Finally, the non-degeneracy of the Euclidean inner product gives $\dim_{\mathbb F_q}\mathcal C^{\perp_E} = n-\dim_{\mathbb F_q}\mathcal C.$ Therefore $\mathcal C=\mathcal C^{\perp_E}$ if and only if $\mathcal C\subseteq\mathcal C^{\perp_E}$ and $\dim_{\mathbb F_q}\mathcal C=n/2$, which proves the final assertion.
\end{proof}

\begin{corollary}\label{cor:inverse-invariant-twist}
Let $\mathcal C\subseteq\mathbb F_q^n$ be a $\Lambda$-multi-twisted code. Suppose that $\Lambda=\Lambda^{-1}$, that is, $\lambda_i^2=1$ for every $1\le i\le\ell$. Then the following statements hold:
\begin{enumerate}
    \item
    We have $V=V'$ and $e=t$; every irreducible factor of $\prod_{i=1}^{\ell}(x^{m_i}-\lambda_i)$ occurs together with its reciprocal. Moreover, $\mathcal H_v=\mathcal G_v$ and $\mathcal H_v'=\mathcal G_v'$ for $s+1\le v\le t$, (for notations refer to $\eqref{eq:Vp-decomp}$ and $\eqref{eq:V-decomp}$).

    \item
    The constituentwise characterizations in \cite[Prop.~4.1]{SharmaChauhanSingh} hold. More precisely, using the notation for the constituent of $\mathcal C$ and $\mathcal C^{\perp_E}$ in \eqref{eq:C_decomp_G_w} and \eqref{eq:eucdual}, respectively:
    \begin{enumerate}
        \item
        $\mathcal C$ is Euclidean self-orthogonal if and only if
        \[
        \begin{aligned}
        \mathcal C_u
        &\subseteq \mathcal C_u^\perp,
        &&1\le u\le s, \qquad \text{and} \qquad
        \mathcal C_v
        \subseteq (\mathcal C_v')^\perp,
        \qquad
        \mathcal C_v'
        \subseteq \mathcal C_v^\perp,
        &&s+1\le v\le t.
        \end{aligned}
        \]

        \item
        $\mathcal C$ is Euclidean self-dual if and only if
        \[
        \begin{aligned}
        \mathcal C_u
        &= \mathcal C_u^\perp,
        &&1\le u\le s,\qquad \text{and} \qquad
        \mathcal C_v
        = (\mathcal C_v')^\perp,
        \qquad
        \mathcal C_v'
        = \mathcal C_v^\perp,
        &&s+1\le v\le t.
        \end{aligned}
        \]
    \end{enumerate}
\end{enumerate}
\end{corollary}

\begin{proof}
Since $\lambda_i=\lambda_i^{-1}$ for every $1\le i\le\ell$, the defining polynomials of $V$ and $V'$ coincide blockwise, and hence $V=V'$. Moreover,
% \[
% (x^{m_i}-\lambda_i)^*
% =
% -\lambda_i(x^{m_i}-\lambda_i^{-1})
% =
% -\lambda_i(x^{m_i}-\lambda_i).
% \] thus
each defining polynomial is self-reciprocal; hence if an irreducible polynomial $g$ divides $\prod_{i=1}^{\ell}(x^{m_i}-\lambda_i)$, then $g^*$ also divides this product. Therefore, there are no unpaired factors, and $e=t$ in \eqref{eq:V-decomp} and \eqref{eq:Vp-decomp}. Furthermore,
\[
\epsilon_{v,i}=\epsilon_{v,i}'
\qquad(s+1\le v\le t,\;1\le i\le\ell).
\]
It follows from \eqref{eq:G-H-space-def} and the definitions of $\mathcal K_v$ and $\mathcal K_v'$ that
\[
\mathcal H_v=\mathcal G_v,\qquad
\mathcal H_v'=\mathcal G_v',\qquad
\mathcal K_v=\mathcal G_v,\qquad
\mathcal K_v'=\mathcal G_v'.
\]

\noindent Under above identifications, $\varphi'=\varphi$. Taking the same ordering of the irreducible factors in the $\pi$ and $\pi'$ maps also gives $\pi'=\pi$. Then the direct sum decomposition in \eqref{eq:V-decomp} and \eqref{eq:Vp-decomp} both contain $\mathcal G_u$ for $1\le u\le s$ and $\mathcal G_v,\mathcal G_v'$ for $s+1\le v\le t$ as constituent spaces. For any two such summands $\mathscr G_\omega$ and $\mathscr H_\Omega$, \eqref{eq:constituent-transfer-map} gives
\begin{equation}\label{eq:psi-inverse-invariant-twist}
\begin{aligned}
\Psi_{\mathscr G_\omega,\mathscr H_\Omega}
&=
P_{\mathscr H_\Omega}'\circ\pi'\circ\varphi'\circ\varphi^{-1}
\circ\pi^{-1}\circ\iota_{\mathscr G_\omega}\\
&=
P_{\mathscr H_\Omega}'\circ\iota_{\mathscr G_\omega}\\
&=
\begin{cases}
\operatorname{id}_{\mathscr G_\omega}, & \mathscr H_\Omega=\mathscr G_\omega,\\
0, & \mathscr H_\Omega\ne\mathscr G_\omega.
\end{cases}
\end{aligned}
\end{equation}
By \eqref{eq:C_decomp_G_w} and \eqref{eq:eucdual}, the constituents of $\mathcal C$ in $\mathcal G_u$, $\mathcal G_v$ and $\mathcal G_v'$ are $\mathcal C_u$, $\mathcal C_v$ and $\mathcal C_v'$, whereas those of $\mathcal C^{\perp_E}$ are $\mathcal C_u^\perp$, $(\mathcal C_v')^\perp$ and $\mathcal C_v^\perp$, respectively. Therefore, Theorem~\ref{thm:corrected-euclidean-criterion} and \eqref{eq:psi-inverse-invariant-twist} give precisely the stated self-orthogonality $2(a)$ and self-duality $2(b)$ conditions.
\end{proof}

%%%%%%%%%%%%%%%%%%%%%%%%%%%%%%%%%%%%%%%%
\subsection{Quantum code constructions}\label{subsec:symplectic-prelim}

We collect the symplectic notions to be used in the sequel and recall the two quantum-code
constructions in~\cite{EGLOO}.

\noindent For a tuple of even length $2n$ over $\mathbb{F}_q$ we split the coordinates into two halves as follows. 
\[
\bar{c}=(\bar{a}\mid \bar{b}),\text{ where } \; \bar{a}=(a_0,\dots,a_{n-1}),\ \ \bar{b}=(b_0,\dots,b_{n-1})\in\mathbb{F}_q^{\,n}.
\]
The \emph{symplectic inner product} of $(\bar{a}\mid \bar{b}),(\bar{u}\mid \bar{v})\in\mathbb{F}_q^{\,2n}$ is
\begin{equation}\label{eq:symp-prelim}
\bigl\langle (\bar{a}\mid \bar{b}),(\bar{u}\mid \bar{v})\bigr\rangle_s
:=\langle \bar{a},\bar{v}\rangle_E-\langle \bar{b},\bar{u}\rangle_E,
\end{equation}
where $\langle\cdot,\cdot\rangle_E$ denotes the Euclidean inner product on
$\mathbb{F}_q^{\,n}$. The form $\langle\cdot,\cdot\rangle_s$ is a non-degenerate
alternating bilinear form on $\mathbb{F}_q^{\,2n}$. For a linear code
$\mathcal{C}\subseteq\mathbb{F}_q^{\,2n}$, its \emph{symplectic dual} is
\[
\mathcal{C}^{\perp_s}=\bigl\{\bar{w}\in\mathbb{F}_q^{\,2n}:\langle \bar{c},\bar{w}\rangle_s=0
\ \text{for all }\bar{c}\in \mathcal{C}\bigr\},
\]
which satisfies $\dim_{\mathbb{F}_q}\mathcal{C}+\dim_{\mathbb{F}_q}\mathcal{C}^{\perp_s}=2n$. The code $\mathcal{C}$
is \emph{symplectic self-orthogonal} if $\mathcal{C}\subseteq \mathcal{C}^{\perp_s}$ and
\emph{symplectic self-dual} if $\mathcal{C}=\mathcal{C}^{\perp_s}$.

\begin{definition}\label{def:swt}
The \emph{symplectic weight} of $\bar{c}=(\bar{a}\mid \bar{b})\in\mathbb{F}_q^{\,2n}$ is
\begin{equation}\label{eq:swt}
\operatorname{swt}(\bar{a}\mid \bar{b})
=\bigl|\{\,i\in\{0,1,\dots,n-1\}:(a_i,b_i)\neq(0,0)\,\}\bigr|,
\end{equation}
that is, the number of coordinate positions at which $c$ is nonzero in at least one of
its two halves. For a subset $S\subseteq\mathbb{F}_q^{\,2n}$, the
\emph{symplectic minimum distance} of $S$ is
\begin{equation}\label{eq:ds}
d_S(S)=\min\bigl\{\operatorname{swt}(x-y):x,y\in S,\ x\neq y\bigr\}.
\end{equation}
\end{definition}

\noindent A quantum stabilizer code with parameters $[\![n,k,d]\!]_q$ encodes $k$ logical
qudits into $n$ physical qudits and corrects up to $\lfloor (d-1)/2\rfloor$ errors.
The link between such codes and classical codes with symplectic inner product over $\mathbb{F}_q$ is provided by the following two results.

\begin{theorem}[Symplectic construction~{\cite[Prop.~II.2]{EGLOO}}]
\label{thm:symp-construction}
Let $\mathcal{C}\subseteq\mathbb{F}_q^{\,2n}$ be an $\mathbb{F}_q$-linear symplectic
self-orthogonal code with parameters $[2n,\,n-k]_q$. Then there exists an
$[\![n,k,d(\mathcal{Q})]\!]_q$ quantum stabilizer code $\mathcal{Q}$ with
\begin{equation}\label{eq:symp-construction}
d(\mathcal{Q})=
\begin{cases}
\operatorname{swt}\!\bigl(\mathcal{C}^{\perp_s}\bigr), & \text{when } \mathcal{C}=\mathcal{C}^{\perp_s};\\[4pt]
\operatorname{swt}\!\bigl(\mathcal{C}^{\perp_s}\setminus C\bigr)\ \ge\
\operatorname{swt}\!\bigl(\mathcal{C}^{\perp_s}\bigr), & \text{when } \mathcal{C}\neq \mathcal{C}^{\perp_s}.
\end{cases}
\end{equation}
\end{theorem}

\noindent When $\mathcal{C}$ is not symplectic self-orthogonal, one can apply the Construction~X procedure to $\mathcal{C}$ as follows.

\begin{theorem}[Construction~X~{\cite[Thm.~III.4]{EGLOO}}]
\label{thm:constructionX}
Let $\mathcal{C}\subseteq\mathbb{F}_q^{\,2n}$ be an $\mathbb{F}_q$-linear code with parameters
$[2n,k]_q$, and set $e:=\tfrac12\bigl(k-\dim_{\mathbb{F}_q}(\mathcal{C}\cap \mathcal{C}^{\perp_s})\bigr)$.
Then there exists an $[\![\,n+e,\ n-k+e,\ d(\mathcal{Q})\,]\!]_q$ quantum stabilizer
code $\mathcal{Q}$ with
\begin{align}
d(\mathcal{Q})
&\ge \min\Bigl\{\operatorname{swt}\!\bigl(\mathcal{C}^{\perp_s}\setminus(\mathcal{C}\cap \mathcal{C}^{\perp_s})\bigr),\
\operatorname{swt}\!\bigl((\mathcal{C}+\mathcal{C}^{\perp_s})\setminus \mathcal{C}\bigr)+1\Bigr\}
\label{eq:cx-1}\\[4pt]
&\ge \min\bigl\{d_S\!\bigl(\mathcal{C}^{\perp_s}\bigr),\ d_S\!\bigl(\mathcal{C}+\mathcal{C}^{\perp_s}\bigr)+1\bigr\},
\label{eq:cx-2}
\end{align}
and
\begin{equation}\label{eq:cx-3}
d(\mathcal{Q})\le \operatorname{swt}\!\bigl(\mathcal{C}^{\perp_s}\setminus(\mathcal{C}\cap \mathcal{C}^{\perp_s})\bigr).
\end{equation}
\end{theorem}

\noindent In particular, Theorem~\ref{thm:symp-construction} produces a quantum code from
any symplectic self-orthogonal multi-twisted code, while
Theorem~\ref{thm:constructionX} applies to an arbitrary multi-twisted code by using $e$ additional qubits to overcome the missing self orthogonality. These are the constructions we apply to the multi-twisted codes in Section~\ref{sec:sympl}. 

Although the notation $e$ is used both for the number of unpaired factors in the factorization of $x^{m_i} -\lambda_i$ (Eq.~\ref{eq:eucdual}) and for the additional qubits in Construction X (Theorem \ref{thm:constructionX}), its meaning will be clear from the context.
%==================== SYMPLECTIC DUALS ====================
\section{Symplectic Duals of Multi-twisted Codes}\label{sec:sympl}

In this section we describe the symplectic dual of a multi-twisted code in terms of
its constituents. For the symplectic inner product on $\mathbb{F}_q^{\,2n}$, we work
with a multi-twisted module over $\mathbb{F}_q[x]$ of $2\ell$ blocks whose total length is $2n$ over $\mathbb{F}_q$.

\subsection{The symplectic dual}
\label{subsec:symplectic-dual}
Fix positive integers $m_1,\ldots,m_{2\ell}$ such that $\gcd(m_i,q)=1$ for $1 \leq i \leq 2\ell$ and $\sum_{i=1}^{\ell}m_i = \sum_{i=1}^{\ell}m_{i+\ell} = n.$ For $\lambda_1,\ldots,\lambda_{2\ell}\in\mathbb F_q^\times$, write
\[
\Lambda_1=(\lambda_1,\ldots,\lambda_\ell),\qquad
\Lambda_2=(\lambda_{\ell+1},\ldots,\lambda_{2\ell}),\qquad
\Lambda=(\Lambda_1,\Lambda_2),\qquad
\widetilde\Lambda=(\Lambda_2,\Lambda_1)
\]
and
\[
\Lambda_1^{-1}=(\lambda_1^{-1},\ldots,\lambda_\ell^{-1}),\qquad
\Lambda_2^{-1}=(\lambda_{\ell+1}^{-1},\ldots,\lambda_{2\ell}^{-1}),\qquad
\Lambda'=(\Lambda_1^{-1},\Lambda_2^{-1}),\qquad
\widetilde\Lambda'=(\Lambda_2^{-1},\Lambda_1^{-1}).
\]
\begin{remark}
    The ordered component lengths associated with $\widetilde\Lambda$ and $\widetilde\Lambda'$ are    $(m_{\ell+1},\ldots,m_{2\ell},m_1,\ldots,m_\ell)$. Thus interchanging the two halves permutes both the twists and their
    corresponding component lengths. 
\end{remark}
\noindent Furthermore, define
\[
V^{(1)}
=
\prod_{i=1}^{\ell}
\frac{\mathbb{F}_q[x]}
     {\langle x^{m_i}-\lambda_i\rangle} \;,
\qquad
V^{(2)}
=
\prod_{i=1}^{\ell}
\frac{\mathbb{F}_q[x]}
     {\langle x^{m_{i+\ell}}-\lambda_{\ell+i}\rangle}
\qquad \text{and} \qquad
V=V^{(1)}\times V^{(2)}.
\]

\noindent so that $V^{(1)},V^{(2)}\cong\mathbb{F}_q^{\,n}$ and $V\cong\mathbb{F}_q^{\,2n}$. The
$\Lambda$-multi-twisted shift on $\mathbb{F}_q^{2n}$ can be expressed as
\[
T_\Lambda(c,c')=\bigl(T_{\Lambda_1}(c),\,T_{\Lambda_2}(c')\bigr),
\qquad c\in \mathbb F_q^n \cong V^{(1)},\ c'\in \mathbb F_q^n \cong V^{(2)}.
\]

\noindent Define the $\mathbb{F}_q$-linear map $\tau:\mathbb{F}_q^{\,n}\times\mathbb{F}_q^{\,n}\longrightarrow
\mathbb{F}_q^{\,n}\times\mathbb{F}_q^{\,n}$ by 
\begin{equation}
\label{eq:tau_map}
\tau(u_1\mid u_2)=(u_2\mid -u_1).
\end{equation}
Then $\tau^{2}=-I$ and $\tau^{-1}=-\tau$; in particular, $\tau$ is an isomorphism of $\mathbb{F}_q$-vector spaces. A direct
computation from Eq.~\eqref{eq:symp-prelim} gives, for all
$(u_1\mid u_2),(v_1\mid v_2)\in\mathbb{F}_q^{\,2n}$,
\begin{equation}\label{eq:symp-euc}
\bigl\langle (u_1\mid u_2),(v_1\mid v_2)\bigr\rangle_s
=\bigl\langle (u_1\mid u_2),\tau(v_1\mid v_2)\bigr\rangle_E
=-\bigl\langle \tau(u_1\mid u_2),(v_1\mid v_2)\bigr\rangle_E .
\end{equation}

\begin{proposition}\label{prop:symp-dual}
For every linear code $\mathcal{C}\subseteq\mathbb{F}_q^{\,2n}$,
\[
\mathcal{C}^{\perp_s}=\tau\bigl(\mathcal{C}^{\perp_E}\bigr)=\tau( \mathcal{C} )^{\perp_E}.
\]
\end{proposition}

\begin{proof}
Both equalities follow from Eq.~\eqref{eq:symp-euc}. For the first,
$(u\mid v)\in \mathcal{C}^{\perp_s}$ if and only if
$\langle (x\mid y),\tau(u\mid v)\rangle_E=0$ for all $(x\mid y)\in \mathcal{C}$ if and only if 
$\tau(u\mid v)\in \mathcal{C}^{\perp_E}$ if and only if
$(u\mid v)\in\tau^{-1}(\mathcal{C}^{\perp_E})=-\tau(\mathcal{C}^{\perp_E})=\tau(\mathcal{C}^{\perp_E})$ (since $\mathcal{C}^{\perp_E}$ is an $\mathbb{F}_q$-subspace). For the second,
$(u\mid v)\in \mathcal{C}^{\perp_s}$ if and only if $\langle\tau(x\mid y),(u\mid v)\rangle_E=0$ for all
$(x\mid y)\in \mathcal{C}$ if and only if $(u\mid v)\in\tau( \mathcal{C} )^{\perp_E}$.
\end{proof}
% As linear transformations on $\mathbb{F}_q^{\,2n}$, we have 
\begin{lemma}\label{lem:tau-shift}
$\tau\circ T_\Lambda=T_{\widetilde{\Lambda}}\circ\tau.$
\end{lemma}

\begin{proof}
Let $(c_1,c_2)\in \mathbb{F}_q^{2n}$. Then
$
\tau\bigl(T_\Lambda(c_1,c_2)\bigr)
=\tau\bigl(T_{\Lambda_1}(c_1),T_{\Lambda_2}(c_2)\bigr)
=\bigl(T_{\Lambda_2}(c_2),-T_{\Lambda_1}(c_1)\bigr)
=T_{\widetilde{\Lambda}}(c_2,-c_1)
=T_{\widetilde{\Lambda}}\bigl(\tau(c_1,c_2)\bigr). 
$
\end{proof}

\begin{corollary}\label{cor:tau-MT}
If $\mathcal{C}$ is a $\Lambda$-MT code, then $\tau( \mathcal{C} )$ is a $\widetilde{\Lambda}$-MT code.
\end{corollary}

\begin{remark}\label{rem:symp-dual-module}
Recall from Section~\ref{subsec:decomp_dual} that the Euclidean dual
$\mathcal{C}^{\perp_E}$ of a $\Lambda$-MT code $\mathcal{C}$ is a $\Lambda^{'}$-MT
code, which is also identified as an $\mathbb{F}_q[x]$-submodule of $\Lambda^{'}$-MT module $V'$ via $\varphi'$. Applying
Corollary~\ref{cor:tau-MT} with $\Lambda^{'}$, the code
$\tau(\mathcal{C}^{\perp_E})$ is a $\widetilde{\Lambda^{'}}$-MT code. Hence, by
Proposition~\ref{prop:symp-dual}, polynomial representation of the symplectic dual
$\mathcal{C}^{\perp_s} = \tau(\mathcal{C}^{\perp_E})$ is an
$\mathbb{F}_q[x]$-submodule of the $\widetilde{\Lambda}'$-MT module
\[
\widetilde V'
:=
\prod_{i=1}^{\ell}
\frac{\mathbb F_q[x]}
     {\langle x^{m_{\ell+i}}-\lambda_{\ell+i}^{-1}\rangle}
\times
\prod_{i=1}^{\ell}
\frac{\mathbb F_q[x]}
     {\langle x^{m_i}-\lambda_i^{-1}\rangle}.
\]
 obtained from $V'$ by interchanging its two
length-$\ell$ halves.
\end{remark}

\subsection{Transferring \texorpdfstring{$\tau$}{tau} to the constituents}
\label{subsec:tau-constituents}

We retain the notation of Section \ref{subsec:symplectic-dual}. By Corollary~\ref{cor:tau-MT}, $\tau$ carries $\Lambda$-MT codes to $\widetilde{\Lambda}$-MT codes. We describe the constituents of $\tau(\mathcal C)$ in terms of those of $\mathcal C$ by transferring $\tau$ to the spaces corresponding to the constituents of $\mathcal{C}$. 

\noindent Let
\begin{equation}
    \widetilde{V}:=V^{(2)}\times V^{(1)}
    =\prod_{i=1}^{\ell}\frac{\mathbb{F}_q[x]}{\langle x^{m_{\ell+i}}-\lambda_{\ell+i}\rangle}
     \times
     \prod_{i=1}^{\ell}\frac{\mathbb{F}_q[x]}{\langle x^{m_i}-\lambda_i\rangle}
\end{equation}
which is the $\widetilde{\Lambda}$-MT module over $\mathbb{F}_q[x]$. The list of polynomials
$x^{m_{\ell+1}}-\lambda_{\ell+1},\dots,x^{m_{2\ell}}-\lambda_{2\ell},
x^{m_1}-\lambda_1,\dots,x^{m_\ell}-\lambda_\ell$ defining $\widetilde{V}$ is a
rearrangement of the list of polynomials defining $V$; consequently, the set
$\{g_1(x),\dots,g_r(x)\}$ of their distinct monic irreducible factors over
$\mathbb{F}_q$, and hence the fields $F_\omega=\mathbb{F}_q[x]/\langle
g_\omega(x)\rangle\cong\mathbb{F}_{q^{d_\omega}}$, are same for $V$ and $\widetilde{V}$. Only, for a fix $\omega$, the multiplicities of $g_\omega$'s in Eq.~\eqref{eq:eps_w_i}, that is $\epsilon_{\omega , i}$, are permuted among $1 \leq i \leq 2 \ell$.

\noindent To record this permutation, let
$\sigma:\{1,\dots,2\ell\}\to\{1,\dots,2\ell\}$ be defined by $\sigma(i)\equiv i+\ell \pmod{2\ell}.$ Note that $\sigma$ is an involution. For $1\le\omega\le r$ and
$1\le i\le 2\ell$, let $\tilde{\epsilon}_{\omega,i}\in\{0,1\}$ denote the multiplicity
of $g_\omega$ at the $i$-th position with respect to $\widetilde{V}$; this is  similar to the definition of $\epsilon_{\omega,i}$ for $V$ in Eq.~\eqref{eq:eps_w_i}. Since the $i$th defining polynomial of $\widetilde V$ is
$x^{m_{\sigma(i)}}-\lambda_{\sigma(i)}$, we have
\begin{equation}
\label{eq:epsilon_and_eps_telds}
\tilde{\epsilon}_{\omega,i}=\epsilon_{\omega,\sigma(i)},
\qquad 1\le \omega\le r,\ 1\le i\le 2\ell.
\end{equation}
Applying the same arguments as in Eq.~\eqref{eq:V_mapsto_Gw} to $\widetilde{V}$  yields
$\widetilde{V}\cong\bigoplus_{\omega=1}^{r}\widetilde{\mathcal{G}_\omega}$, where, for each
$\omega$,
\begin{equation}\label{eq:G-tilde}
\widetilde{\mathcal{G}_\omega}
=\bigl(\tilde{\epsilon}_{\omega,1}F_\omega,\dots,\tilde{\epsilon}_{\omega,2\ell}F_\omega\bigr)
=\bigl(\epsilon_{\omega,\ell+1}F_\omega,\dots,\epsilon_{\omega,2\ell}F_\omega,\,
        \epsilon_{\omega,1}F_\omega,\dots,\epsilon_{\omega,\ell}F_\omega\bigr)
\end{equation}
is an $\epsilon_\omega$-dimensional $F_\omega$-vector space, with
$\epsilon_\omega=\sum_{i=1}^{2\ell}\epsilon_{\omega,i}
=\sum_{i=1}^{2\ell}\tilde{\epsilon}_{\omega,i}$. We write
$\widetilde{\varphi}:\mathbb{F}_q^{2n}\to\widetilde{V}$ and
$\widetilde{\pi}:\widetilde{V}\to\bigoplus_{\omega=1}^{r}\widetilde{\mathcal{G}_\omega}$ for the
analogs of $\varphi$ (in Eq.~\eqref{eq:crt_iso}) and $\pi$ (in Eq.~\eqref{eq:V_mapsto_Gw}) respectively. Here $\widetilde{\varphi}$ uses the ordered component lengths $(m_{\ell+1},\cdots,m_{2\ell},$ $m_1,\cdots,m_\ell)$, and
$\widetilde{\pi}$ uses reduction modulo the factors $g_1,\ldots,g_r$ in same ordered as $\pi$.

\noindent Next, define $\widetilde{\tau}:V\to\widetilde{V}$ by
\begin{equation}\label{eq:tau-tilde-def}
\widetilde{\tau}\bigl(a_1(x),\dots,a_{2\ell}(x)\bigr)
=\bigl(a_{\ell+1}(x),\dots,a_{2\ell}(x),\,-a_1(x),\dots,-a_\ell(x)\bigr)
\end{equation}
and define
$\tau_\omega:\mathcal{G}_\omega\to\widetilde{\mathcal{G}_\omega}$ by
\begin{equation}
\label{eq:avatar_of_tau}
\tau_\omega(x_1,\dots,x_{2\ell})
=(x_{\ell+1},\dots,x_{2\ell},\,-x_1,\dots,-x_\ell)
\end{equation}
for each $\omega\in\{1,\dots,r\}$. Maps $\widetilde{\tau}$ and $\tau_\omega$ are the polynomial and constituent-level avatars of $\tau$, as the following lemma makes this precise.

\begin{figure}[htbp]
\centering
\[
\begin{tikzcd}[column sep=large,row sep=large]
\mathbb{F}_{q}^{\,2n}
  \arrow[r,"\tau"]
  \arrow[d,"\varphi"']
&
\mathbb{F}_{q}^{\,2n}
  \arrow[d,"\widetilde{\varphi}"]
\\
V
  \arrow[r,"\widetilde{\tau}"]
  \arrow[d,"\pi"']
&
\widetilde{V}
  \arrow[d,"\widetilde{\pi}"]
\\
\displaystyle\bigoplus_{\omega} \mathcal{G}_{\omega}
  \arrow[r,"\oplus_{\omega}\tau_{\omega}"]
&
\displaystyle\bigoplus_{\omega} \widetilde{\mathcal{G}}_{\omega}
\end{tikzcd}
\]
\caption{Commutative diagram illustrating the decomposition of the map $\tau$ through the constituent spaces $\mathcal{G}_{\omega}$.}
\label{fig:decomposition-diagram}
\end{figure}
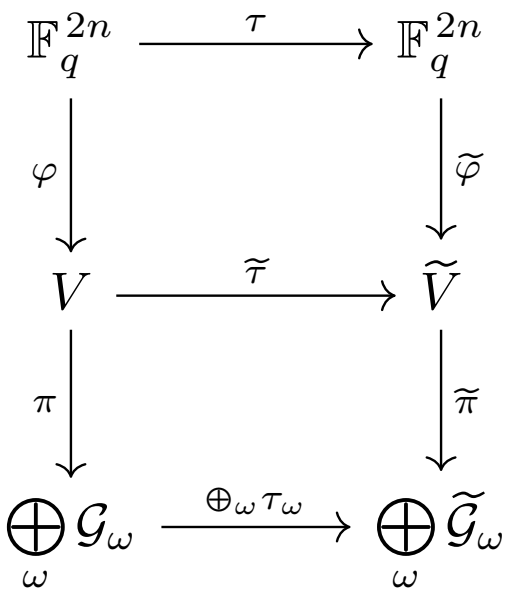

\begin{lemma}\label{lem:tau-omega}
With the notation above, the following hold.
\begin{enumerate}[label=\textup{(\alph*)}]
\item $\widetilde{\tau}$ is an $\mathbb{F}_q[x]$-module isomorphism satisfying
      $\widetilde{\tau}\circ\varphi=\widetilde{\varphi}\circ\tau$; in particular,
      $\widetilde{\tau}(V)=\widetilde{V}$.
\item For each $\omega\in\{1,\dots,r\}$, the map $\tau_\omega$ is a well-defined
      $F_\omega$-linear isomorphism with its inverse given by $\tau_\omega^{-1}(y_1,\dots,y_{2\ell}) =(-y_{\ell+1},\dots,-y_{2\ell},\,y_1,\dots,y_\ell).$

\item 
      \begin{equation}\label{eq:pi-intertwine}
      \widetilde{\pi}\circ\widetilde{\tau}
      =\Bigl(\oplus_{\omega=1}^{r}\tau_\omega\Bigr)\circ\pi,
      \end{equation}
      where
      $\oplus_\omega\tau_\omega:
       \bigoplus_{\omega=1}^{r}\mathcal{G}_\omega\to\bigoplus_{\omega=1}^{r}\widetilde{\mathcal{G}_\omega}$
      is given by $(z_1,\dots,z_r)\mapsto(\tau_1(z_1),\dots,\tau_r(z_r))$.

\end{enumerate}
\end{lemma}

\begin{proof}
(a) For $1\le j\le \ell$, the $j$-th component of $\widetilde{\tau}(a(x))$ is
$a_{\ell+j}(x)\in\mathbb{F}_q[x]/\langle x^{m_{\ell+j}}-\lambda_{\ell+j}\rangle$,
which is precisely the $j$-th block of $\widetilde{V}=V^{(2)}\times V^{(1)}$; the case
$\ell+1\le j\le 2\ell$ is analogous. Hence $\widetilde{\tau}$ is well defined.
Since multiplication by $x$ performed blockwise on $V$ and $\widetilde{V}$, we have $\widetilde{\tau}\bigl(x\cdot a(x)\bigr)=x\cdot\widetilde{\tau}(a(x))$
for all $a(x)\in V$; together with $\mathbb{F}_q$-linearity, this shows that
$\widetilde{\tau}$ is an $\mathbb{F}_q[x]$-module isomorphism. Its
inverse is given by $(b_1(x),\dots,b_{2\ell}(x))\mapsto
(-b_{\ell+1}(x),\dots,-b_{2\ell}(x),\,b_1(x),\dots,b_\ell(x))$, whence
$\widetilde{\tau}(V)=\widetilde{V}$. To verify the identity $\widetilde{\tau}\circ\varphi=\widetilde{\varphi}\circ\tau$ it suffices to show that they
agree on an arbitrary $\bar a=(u_1\mid u_2)\in\mathbb{F}_q^{n}\times\mathbb{F}_q^{n}$.
By Eq.~\eqref{eq:crt_iso}, $\varphi(\bar a)=(a_1(x),\dots,a_{2\ell}(x))$ where
the blocks $(a_1(x),\dots,a_\ell(x))$ and $(a_{\ell+1}(x),\dots,a_{2\ell}(x))$
correrspond $u_1$ and $u_2$, respectively. By
Eq.~\eqref{eq:tau-tilde-def},
\[
\widetilde{\tau}\bigl(\varphi(\bar a)\bigr)
=\bigl(a_{\ell+1}(x),\dots,a_{2\ell}(x),\,-a_1(x),\dots,-a_\ell(x)\bigr).
\]
On the other hand, $\tau(\bar a)=(u_2\mid -u_1)$ by Eq.~\eqref{eq:tau_map}. Let $\widetilde{m}_1, \widetilde{m}_2, \cdots , \widetilde{m}_{2\ell}$ and $\widetilde{\lambda}_1, \widetilde{\lambda}_2, \cdots , \widetilde{\lambda}_{2\ell}$ be such that $\widetilde{V} \cong \prod_{i=1}^{2\ell} \mathbb{F}_q[x]/\langle x^{\widetilde{m}_i} - \widetilde{\lambda}_i \rangle$. Then $\widetilde{m}_i = m_{\sigma(i)}$ for $ 1 \leq i \leq 2 \ell$ and we get  $\widetilde{\varphi}\bigl(\tau(\bar a)\bigr)
=\bigl(a_{\ell+1}(x),\dots,a_{2\ell}(x),\,-a_1(x),\dots,-a_\ell(x)\bigr).$ Hence $\widetilde{\tau}\circ\varphi =\widetilde{\varphi}\circ\tau$.
\\\\
(b) Let $(x_1,\dots,x_{2\ell})\in \mathcal{G}_\omega$ so that $x_i\in\epsilon_{\omega,i}F_\omega$
for $1\le i\le 2\ell$. For $1\le j\le\ell$, the $j$-th component of
$\tau_\omega(x_1,\dots,x_{2\ell})$ is
$x_{\ell+j}\in\epsilon_{\omega,\ell+j}F_\omega
=\epsilon_{\omega,\sigma(j)}F_\omega=\tilde{\epsilon}_{\omega,j}F_\omega$,
and for $\ell+1\le j\le 2\ell$ it is
$-x_{j-\ell}\in\epsilon_{\omega,j-\ell}F_\omega
=\epsilon_{\omega,\sigma(j)}F_\omega=\tilde{\epsilon}_{\omega,j}F_\omega$.
Hence $\tau_\omega(x_1,\dots,x_{2\ell})\in\widetilde{\mathcal{G}_\omega}$, so $\tau_\omega$ is
well defined. Since $\tau_\omega$ only permutes coordinates and changes signs, it is $F_\omega$-linear. The stated inverse is well defined and verifies that
$\tau_\omega$ is an $F_\omega$-linear isomorphism. In particular,
$\tau_\omega(\mathcal{G}_\omega)=\widetilde{\mathcal{G}_\omega}$, and
$\dim_{F_\omega}\widetilde{\mathcal{G}_\omega}=\dim_{F_\omega}\mathcal{G}_\omega=\epsilon_\omega$.
%That $\tau_\omega$ is $\mathbb{F}_q$ linear with stated inverse is immediate, hence it is an isomorphism.
\\\\
(c) Fix $a(x)=(a_1(x),\dots,a_{2\ell}(x))\in V$ and $\omega\in\{1,\dots,r\}$. By
Eq.~\eqref{eq:V_mapsto_Gw}, the $\omega$-th component of $\pi(a(x))$ is
\[
\Bigl(\epsilon_{\omega,1}\,a_1(x)+\langle g_\omega(x)\rangle,\;\dots,\;
      \epsilon_{\omega,2\ell}\,a_{2\ell}(x)+\langle g_\omega(x)\rangle\Bigr)\in \mathcal{G}_\omega,
\]
so the $\omega$-th component of
$\bigl(\oplus_\omega\tau_\omega\bigr)(\pi(a(x)))$ equals

\begin{equation}
\label{eq:sum_tau_pi_map_image}
    \Bigl( \; \big(  \; \epsilon_{\omega,\ell+i}\,a_{\ell+i}(x)+\langle g_\omega(x)\rangle \; \big)_{i=1}^{\ell} \; , \;    
      \big( \; -\epsilon_{\omega,i}\,a_i(x)+\langle g_\omega(x)\rangle \; \big)_{i=1}^{\ell} \; \Bigr).
\end{equation}
On the other hand, applying $\widetilde{\pi}$ to
$\widetilde{\tau}(a(x))$ (see Eq.~\eqref{eq:tau-tilde-def}) and using
$\tilde{\epsilon}_{\omega,i}=\epsilon_{\omega,\sigma(i)}$, the $\omega$-th component
of $\widetilde{\pi}(\widetilde{\tau}(a(x)))$ is the same as in Eq.~\eqref{eq:sum_tau_pi_map_image}. As $a(x)$ and
$\omega$ are arbitrary, Eq.~\eqref{eq:pi-intertwine} follows.
\end{proof}

\noindent The constituents of $\tau( \mathcal{C} )$ are now immediate.

\begin{corollary}\label{cor:constituents-tauC}
Let $\mathcal{C}\subseteq\mathbb{F}_q^{2n}$ be a $\Lambda$-MT code with
decomposition $\mathcal{C}\cong\bigoplus_{\omega=1}^{r}\mathcal{C}_\omega$, where
$\mathcal{C}_\omega\subseteq \mathcal{G}_\omega$ is an $F_\omega$-subspace for each $\omega$  (see section \ref{subsec:decomp_dual}). Then the $\widetilde{\Lambda}$-MT
code $\tau( \mathcal{C} )$ has following decomposition
\[
\tau( \mathcal{C} )\;\cong\;\bigoplus_{\omega=1}^{r}\tau_\omega(\mathcal{C}_\omega),
\]
where  $\tau_\omega(\mathcal{C}_\omega)\subseteq\widetilde{\mathcal{G}_\omega}$ is the $\omega$-th
constituent of $\tau( \mathcal{C} )$ for each $\omega\in\{1,\dots,r\}$. Moreover,
$\dim_{F_\omega}\tau_\omega(\mathcal{C}_\omega)=\dim_{F_\omega}\mathcal{C}_\omega$ so that
$\dim_{\mathbb{F}_q}\tau( \mathcal{C} )=\dim_{\mathbb{F}_q}\mathcal{C}$.
\end{corollary}

\begin{proof}
By \Cref{lem:tau-omega}(a), $\widetilde{\tau}(\varphi(\mathcal{C}))
=\widetilde{\varphi}(\tau( \mathcal{C} ))$, so the image of $\tau( \mathcal{C} )$ in $\widetilde{V}$ under $\widetilde{\varphi}$ is
$\widetilde{\tau}(\varphi(\mathcal{C}))$. Applying $\widetilde{\pi}$ and using
Eq.~\eqref{eq:pi-intertwine} together with
$\pi(\varphi(\mathcal{C}))=\bigoplus_{\omega}\mathcal{C}_\omega$, we obtain
\[
\widetilde{\pi}\bigl(\widetilde{\tau}(\varphi(\mathcal{C}))\bigr)
=\Bigl(\oplus_{\omega}\tau_\omega\Bigr)\Bigl(\bigoplus_{\omega}\mathcal{C}_\omega\Bigr)
=\bigoplus_{\omega=1}^{r}\tau_\omega(\mathcal{C}_\omega).
\]
The dimension statements follow from \Cref{lem:tau-omega}(b).
\end{proof}

%%%%%%%%%%%%%%%%%%%%%%%%%%%%%%%%%%%%%%%%%%%%%%%%%%%%%%%%%%%%

\subsection{Constituent description of the symplectic dual}
\label{subsec:symp-dual-constituents}

Recall from \eqref{eq:compact_V_V'_C_C'} that the $\Lambda'$-MT module $V'$ and the Euclidean dual $\mathcal C^{\perp_E}$ of a $\Lambda$-MT code $\mathcal C$ have the following decompositions:
\begin{equation}
\label{eq:symp-euc- constituents} 
V' \cong \bigoplus_{\Omega=1}^{r}\mathscr H_\Omega =\pi'(V'),
\qquad
\mathcal{C}^{\perp_E} \cong \bigoplus_{\Omega=1}^{r}\mathscr D_\Omega=\pi'\bigl(\varphi'(\mathcal C^{\perp_E})\bigr),
\end{equation}
where $\mathscr D_\Omega\subseteq\mathscr H_\Omega$ for $1\leq\Omega\leq r$. In \eqref{eq:symp-euc- constituents} the maps $\varphi'$ and $\pi'$ are the isomorphisms defined for the $\Lambda'$-MT module in the same manner as $\varphi$ and $\pi$ are defined for the $\Lambda$-MT module in
\eqref{eq:crt_iso} and \eqref{eq:V_mapsto_Gw}, respectively. Recall from Remark~\ref{rem:symp-dual-module}
that $\widetilde V'$ is the
$\widetilde\Lambda'$-MT module obtained from $V'$ by interchanging its two halves. 
Thus the defining polynomials of $V'$ and
$\widetilde V'$ are the same, up to their order, and hence they have the same irreducible factors. %Moreover, the  irreducible factors of $V'$ are the  reciprocals of those of $V$, up to nonzero scalar multiples, so both modules have the same number, $r$, of distinct irreducible factors. 
Now we define the analogs of $\widetilde\tau$ and $\tau_\omega$ for $\widetilde\Lambda'$ (see \eqref{eq:tau-tilde-def} and \eqref{eq:avatar_of_tau}, respectively).

\begin{equation}\label{eq:tau-tilde-prime}
\begin{aligned} \widetilde\tau':V':\longrightarrow\widetilde{V}'\qquad \rm{ as }\qquad 
&\widetilde\tau'
\bigl(b_1(x),\ldots,b_{2\ell}(x)\bigr)
\; = \; 
\bigl(b_{\ell+1}(x),\ldots,b_{2\ell}(x),
-b_1(x),\ldots,-b_\ell(x)\bigr).
\end{aligned}
\end{equation}
For each $1\leq\Omega\leq r$, define 
\begin{equation}
\label{eq:H_telda_def}
    \widetilde{\mathscr H}_\Omega
    =\bigl\{
    (z_{\ell+1},\ldots,z_{2\ell},
    z_1,\ldots,z_\ell):
    (z_1,\ldots,z_{2\ell})
    \in\mathscr H_\Omega\bigr\}.
\end{equation}
the corresponding constituent-level avatars of map $\tau$ are
\begin{equation}\label{eq:tau-Omega}
\begin{aligned}
\tau_\Omega:\mathscr H_\Omega 
&\longrightarrow\widetilde{\mathscr H}_\Omega,  \qquad \text{as} \qquad
(z_1,\ldots,z_{2\ell})
\longmapsto
(z_{\ell+1},\ldots,z_{2\ell},
-z_1,\ldots,-z_\ell).
\end{aligned}
\end{equation}
Further let $\widetilde\varphi':\mathbb F_q^{2n} \longrightarrow\widetilde V'$ and
$\widetilde\pi':\widetilde V'
\longrightarrow\bigoplus_{\Omega=1}^{r}
\widetilde{\mathscr H}_\Omega$ be the isomorphisms defined in the same manner
as $\widetilde\varphi$ and $\widetilde\pi$
in Subsection~\ref{subsec:tau-constituents},
respectively, for the inverse twist $\Lambda'$.

\noindent The transfer of $\tau$ to the constituents developed in the preceding subsection is valid for an arbitrary twist vector $\Lambda$, and in particular for the inverse twist $\Lambda' = \Lambda^{-1}$. In particular, by Lemma~\ref{lem:tau-omega},
$\widetilde\tau'$ is an
$\mathbb F_q[x]$-module isomorphism and each
$\tau_\Omega$ is a linear isomorphism over
the extension field associated with
$\mathscr H_\Omega$. Moreover by Corllary~\ref{cor:tau-MT} and Corollary~\ref{cor:constituents-tauC}, we have
\begin{equation}\label{eq:tilde-Vp-decomp}
\widetilde\pi'(\widetilde V')
=\bigoplus_{\Omega=1}^{r}
\widetilde{\mathscr H}_\Omega. \qquad \text{and} \qquad 
\tau(\mathcal{C}^{\perp_E}) \cong \widetilde{\pi}' \circ \widetilde{\varphi}' (\tau(\mathcal{C}^{\perp_E})) = \bigoplus\limits_{\Omega=1}^r \tau_\Omega(\mathscr{D}_\Omega)
\end{equation}
This helps us describe the constituents of symplectic dual ($\mathcal{C}^{\perp_s}$) through the constituents of the Euclidean dual ($\mathcal{C}^{\perp_E}$). Further using the description of constituents of Euclidean dual ($\mathcal{C}^{\perp_E}$) in term of consituents of $\mathcal{C}$ we can describe the constituent of ($\mathcal{C}^{\perp_s}$) in terms of constituents of $\mathcal{C}$. 
We follow the notation and terminology of  Section~\ref{subsec:decomp_dual}. In particular, the indices $\{1, \dots, r\}$ are rearranged as $1 \le u \le s$, $s+1 \le v \le t$, and $t+1 \le p \le e$, corresponding to the self-reciprocal factors $g_u$ (SR), the reciprocal pairs $g_v, g_v^*$ (RP), and the unpaired factors $g_p$ (U) respectively. Accordingly, the constituents of $\mathcal{C}^{\perp_E}$ lie in $\mathcal{G}_u$ for (SR), in $\mathcal{H}_v$ and $\mathcal{H}_v'$ for (RP), and in $\mathcal{G}_p'$ for (U). The dual at the constituent level is given by the form $[\cdot,\cdot]$ described in \cite[Eq.~(4.4)]{SharmaChauhanSingh}. 
For convenience, we denote the maps $\tau_\Omega$ defined in \eqref{eq:tau-Omega} by $\tau_u$, $\tau_v$, $\tau_{v'}$
and $\tau_{p'}$ when their domains are $\mathcal G_u$, $\mathcal H_v$, $\mathcal H_v'$ and $\mathcal G_p'$, respectively. 

\begin{theorem}\label{thm:symp-constituents}
Let $\mathcal{C}$ be a $\Lambda$-MT code with constituent as in Section~\ref{subsec:decomp_dual}. Then the symplectic dual of $\mathcal{C}$ decomposes as:
\begin{equation}
    \mathcal{C}^{\perp_s} \cong \bigoplus_{u=1}^s \tau_u(\mathcal{C}_u^{\perp}) \oplus \bigoplus_{v=s+1}^t \left( \tau_v((\mathcal{C}_v^{\prime})^{\perp}) \oplus \tau_{v'}(\mathcal{C}_v^{\perp}) \right) \oplus \bigoplus_{p=t+1}^e \tau_{p'}(\mathcal{C}_p^{\perp}),
\end{equation}
where $\mathcal C_u^\perp$, $(\mathcal C_v')^\perp$, $\mathcal C_v^\perp$ and $\mathcal C_p^\perp$ are the constituents of $\mathcal C^{\perp_E}$ in $\mathcal G_u$, $\mathcal H_v$, $\mathcal H_v'$ and $\mathcal G_p'$, respectively, as in \eqref{eq:eucdual_notation}, and $\tau_v, \, \tau_{v'}, \, \tau_{p'}$ denotes constituent-level avatars of $\tau$, as described in Eq~\eqref{eq:avatar_of_tau}, attached to $\mathcal{H}_v$, $\mathcal{H}_v'$, $\mathcal{G}_p'$ respectively.
\end{theorem}

\begin{proof}
By Proposition~\ref{prop:symp-dual}, $\mathcal{C}^{\perp_s} = \tau\big(\mathcal{C}^{\perp_E}\big)$. It suffices to apply $\tau$ to the constituents of $\mathcal{C}^{\perp_E}$. By \cite{SharmaChauhanSingh}, the Euclidean dual is decomposed as
\[
    \mathcal{C}^{\perp_E} \cong \bigoplus_{u=1}^s \mathcal{C}_u^{\perp}
    \oplus \bigoplus_{v=s+1}^t \big( (\mathcal{C}_v')^{\perp} \oplus \mathcal{C}_v^{\perp} \big)
    \oplus \bigoplus_{p=t+1}^e \mathcal{C}_p^{\perp},
\]
with $\mathcal{C}_u^{\perp} \subseteq \mathcal{G}_u$, $(\mathcal{C}_v')^{\perp} \subseteq \mathcal{H}_v$, $\mathcal{C}_v^{\perp} \subseteq \mathcal{H}_v'$, and $\mathcal{C}_p^{\perp} \subseteq \mathcal{G}_p'$. Applying Corollary~\ref{cor:constituents-tauC} to the $\Lambda'$-MT code $\mathcal{C}^{\perp_E}$, the map $\tau$ sends each constituent to its image under the associated constituent map, namely $\tau_u$ on $\mathcal{G}_u$, $\tau_v$ on $\mathcal{H}_v$, $\tau_{v'}$ on $\mathcal{H}_v'$, and $\tau_{p'}$ on $\mathcal{G}_p'$. This yields the asserted decomposition.
\end{proof}

Theorem~\ref{thm:symp-constituents} is a decomposition of $\mathcal C^{\perp_s}$ in the $\widetilde{\Lambda'}$-MT module $\widetilde V'$, whereas $\mathcal C$ is decomposed in the $\Lambda$-MT module $V$. For an arbitrary twist vector these two modules need not coincide. Consequently, the inclusion $\mathcal C\subseteq\mathcal C^{\perp_s}$ cannot in general be tested by comparing constituents carrying the same factor label; in particular, the absence of $g_p^*$ from the factorization defining $V$ does not imply that a self-orthogonal code must satisfy $\mathcal C_p=\{0\}$.

\begin{example} 
Let $q=5$, $\ell=2$, $m_1=m_2=m_3=m_4=1$, and take $\Lambda_1=(2,2)$ and $\Lambda_2=(1,1)$. The distinct factors defining $V$ are $g_u(x)=x-1$, which is self-reciprocal, and $g_p(x)=x-2$, whose monic reciprocal $x-3$ does not occur in $V$. Thus $g_p$ is unpaired. Let
\[
\mathcal C=\operatorname{Span}_{\mathbb F_5}\{(1,0\mid 0,0)\}.
\]
Then $\mathcal C$ is a $\Lambda$-MT code and
\[
\mathcal C^{\perp_s}=\{(a,b\mid 0,d):a,b,d\in\mathbb F_5\},
\]
so $\mathcal C\subseteq\mathcal C^{\perp_s}$ although its $g_p$-constituent is nonzero. Indeed, $\Lambda'=(3,3,1,1)$ and $\widetilde{\Lambda'}=(1,1,3,3)$; hence the same coefficient vector $(1,0\mid0,0)$ belongs to the constituent attached to the self-reciprocal factor $x-1$. $\qed$
\end{example}
\noindent Thus a constituent, corresponding to an unpaired type factor, from $\mathcal{C}$ may contribute to a constituent of $\mathcal C^{\perp_s}$ corresponding to a different type of factor, and no vanishing condition on $\mathcal C_p$ follows in general. 

\subsection{A constituentwise criterion for symplectic self-orthogonality}
\label{subsec:symp-self-orthogonality}

By \eqref{eq:symp-euc},
\begin{equation}\label{eq:symp-inclusion-euclidean}
\mathcal C\subseteq\mathcal C^{\perp_s}
\quad\Longleftrightarrow\quad
\tau(\mathcal C)\subseteq\mathcal C^{\perp_E}.
\end{equation}

\noindent Recall the notations for the spaces $\mathscr G_\omega$ and $\mathscr H_\Omega$, embeddings $\iota_{\mathscr G_\omega}$ and projections $P_{\mathscr H_\Omega}'$ from Remark~\eqref{rem:constituent-map-notation} and define

\begin{equation}\label{eq:symplectic-constituent-transfer-map}
\Psi^{\,s}_{\mathscr G_\omega,\mathscr H_\Omega}
:=P_{\mathscr H_\Omega} ' \circ \pi' \circ \varphi'    \circ \tau \circ \varphi^{-1} \circ \pi^{-1} \circ \iota_{\mathscr G_\omega}
:\mathscr G_\omega \longrightarrow\mathscr H_\Omega.
\end{equation}

\noindent Since every map in this composition is $\mathbb F_q$-linear, $\Psi^{\,s}_{\mathscr G_\omega,\mathscr H_\Omega}$ is $\mathbb F_q$-linear. Thus, for a subspace $\mathcal C_\omega\subseteq\mathscr G_\omega$, the image $\Psi^{\,s}_{\mathscr G_\omega,\mathscr H_\Omega}(\mathcal C_\omega)$ is an $\mathbb F_q$-linear subspace of $\mathscr H_\Omega$, but need not be linear over the extension field associated with $\mathscr H_\Omega$.
\vspace{0.15cm}

\begin{remark}
\label{rem:reason_for_proof_III}
As we mentioned in \ref{rem:reason_for_proof_II}, some of the results in this section also follow directly from the preceding constructions and established identities. Nevertheless, we include their proofs for completeness and to make the role of the constituent maps in obtaining the stated conclusions explicit.
\end{remark}

\begin{theorem}\label{thm:corrected-symplectic-criterion}
Let $\mathcal C\subseteq\mathbb F_q^{2n}$ be a $\Lambda$-multi-twisted code
with constituents $\mathcal C_u\subseteq\mathcal G_u$,
$\mathcal C_v\subseteq\mathcal G_v$,
$\mathcal C_v'\subseteq\mathcal G_v'$ and
$\mathcal C_p\subseteq\mathcal G_p$, where
$1\le u\le s$, $s+1\le v\le t$ and $t+1\le p\le e$.
Then $\mathcal C$ is symplectic self-orthogonal if and only if, for every
$1 \leq \omega \leq r$, the following
inclusions hold:

\begin{equation}
\label{eq:corrected-symplectic-inclusions}
\begin{aligned}
\Psi^{\,s}_{\mathscr G_\omega,\mathcal G_u}(\mathscr C_\omega)
&\subseteq\mathcal C_u^\perp,
&&1\le u\le s,\\
\Psi^{\,s}_{\mathscr G_\omega,\mathcal H_v}(\mathscr C_\omega)
&\subseteq(\mathcal C_v')^\perp,
&&s+1\le v\le t,\\
\Psi^{\,s}_{\mathscr G_\omega,\mathcal H_v'}(\mathscr C_\omega)
&\subseteq\mathcal C_v^\perp,
&&s+1\le v\le t,\\
\Psi^{\,s}_{\mathscr G_\omega,\mathcal G_p'}(\mathscr C_\omega)
&\subseteq\mathcal C_p^\perp,
&&t+1\le p\le e.
\end{aligned}
\end{equation}
Hence, $\mathcal C$ is symplectic self-dual if and only if for every $1 \leq \omega \leq r$  \eqref{eq:corrected-symplectic-inclusions} holds and $\dim_{\mathbb F_q}\mathcal C=n$.
\end{theorem}

\begin{proof}
Suppose first that $\mathcal C\subseteq\mathcal C^{\perp_s}$.
Fix a $\omega \in \{1, \cdots , r\}$ and $A\in\mathcal C_\omega$.
Since $\pi(\varphi(\mathcal C))$ is the direct sum of its constituents,
\[
\bar c
:=\varphi^{-1}\!\left(\pi^{-1}\!\left(\iota_{\mathscr G_\omega}(A)\right)\right)
\in\mathcal C.
\]
By \eqref{eq:symp-inclusion-euclidean},
$\tau(\bar c)\in\mathcal C^{\perp_E}$. Therefore, for every summand $\mathscr H_\Omega$,
\[
\begin{aligned}
\Psi^{\,s}_{\mathscr G_\omega,\mathscr H_\Omega}(A)
&=P_{\mathscr H_\Omega}'\!\left(\pi'(\varphi'(\tau(\bar c)))\right) \;
\in P_{\mathscr H_\Omega}'\!\left(
\pi'(\varphi'(\mathcal C^{\perp_E}))\right).
\end{aligned}
\]
Using \eqref{eq:eucdual_notation} and \eqref{eq:constituent-projections} for each summand $\mathscr H_\Omega$ gives the four inclusions in \eqref{eq:corrected-symplectic-inclusions}.

\noindent Conversely, suppose that all inclusions in \eqref{eq:corrected-symplectic-inclusions} holds. For $\bar c\in\mathcal C$, write can uniquely express
\[
\pi(\varphi(\bar c))
=\sum_{u=1}^s\iota_{\mathcal G_u}(A_u)
+\sum_{v=s+1}^t\bigl(\iota_{\mathcal G_v}(A_v)
+\iota_{\mathcal G_v'}(A_v')\bigr)
+\sum_{p=t+1}^e\iota_{\mathcal G_p}(A_p),
\]
for some $A_u\in\mathcal C_u$, $A_v\in\mathcal C_v$,
$A_v'\in\mathcal C_v'$ and $A_p\in\mathcal C_p$.
For any summand $\mathscr H_\Omega$ of $\pi'(V')$, applying the $\mathbb F_q$-linear map
\[
P_{\mathscr H_\Omega}'\circ\pi'\circ\varphi'\circ\tau
\circ\varphi^{-1}\circ\pi^{-1}
\]
to the preceding equality gives
\[
\begin{aligned}
P_{\mathscr H_\Omega}'\!\left(\pi'(\varphi'(\tau(\bar c)))\right)
={}&\sum_{u=1}^s\Psi^{\,s}_{\mathcal G_u,\mathscr H_\Omega}(A_u) \; + \; \sum_{v=s+1}^t
\left(\Psi^{\,s}_{\mathcal G_v,\mathscr H_\Omega}(A_v)
+\Psi^{\,s}_{\mathcal G_v',\mathscr H_\Omega}(A_v')\right) \; + \; \sum_{p=t+1}^e\Psi^{\,s}_{\mathcal G_p,\mathscr H_\Omega}(A_p).
\end{aligned}
\]
By the assumed inclusions and the $\mathbb F_q$ linearity of the constituent of $\mathcal C^{\perp_E}$, we have 
\[
\pi'(\varphi'(\tau(\bar c)))
\in\pi'(\varphi'(\mathcal C^{\perp_E})).
\]
The bijectivity of $\pi'$ and $\varphi'$ yields
$\tau(\bar c)\in\mathcal C^{\perp_E}$. Thus
$\tau(\mathcal C)\subseteq\mathcal C^{\perp_E}$, which proves
$\mathcal C\subseteq\mathcal C^{\perp_s}$ by
\eqref{eq:symp-inclusion-euclidean}.
\end{proof}

\begin{corollary}\label{cor:symp-constituent-criterion}
Let $\mathcal C\subseteq\mathbb F_q^{2n}$ be a
$\Lambda$-MT code with constituent decomposition
$\pi(\varphi(\mathcal C))
=\bigoplus_{\omega=1}^{r}\mathscr C_\omega$,
and let
$\pi'(\varphi'(\mathcal C^{\perp_E}))
=\bigoplus_{\Omega=1}^{r}\mathscr D_\Omega$.
For every $1\leq\omega,\Omega\leq r$, define
the $\mathbb F_q$-linear map
\begin{equation}\label{eq:symp-transfer-tilde}
\begin{aligned}
\widehat{\Psi}^{\,s}_{\mathscr G_\omega,
\widetilde{\mathscr H}_\Omega}
:={}&
\widetilde P'_{\widetilde{\mathscr H}_\Omega}
\circ\widetilde\pi'
\circ\widetilde\varphi'
\circ\varphi^{-1}
\circ\pi^{-1}
\circ\iota_{\mathscr G_\omega},
\end{aligned}
\end{equation}
where
$\widetilde P'_{\widetilde{\mathscr H}_\Omega}$
denotes the projection onto
$\widetilde{\mathscr H}_\Omega$.

Then $\mathcal C$ is symplectic self-orthogonal
if and only if
\begin{equation}\label{eq:symp-tilde-inclusions}
\widehat{\Psi}^{\,s}_{\mathscr G_\omega,
\widetilde{\mathscr H}_\Omega}
(\mathscr C_\omega)
\subseteq
\tau_\Omega(\mathscr D_\Omega)
\end{equation}
for every $1\leq\omega,\Omega\leq r$.
Moreover, $\mathcal C$ is symplectic self-dual
if and only if these inclusions hold and
$\dim_{\mathbb F_q}\mathcal C=n$.
\end{corollary}

\begin{proof}
By Lemma~\ref{lem:tau-omega}, applied to the inverse
twist $\Lambda'$, we have
\[
\widetilde\pi'\circ\widetilde\varphi'\circ\tau
=
\left(\bigoplus_{\Omega=1}^{r}\tau_\Omega\right)
\circ\pi'\circ\varphi'.
\]
Since $\tau^{-1}=-\tau$, it follows from
\eqref{eq:symplectic-constituent-transfer-map}
and \eqref{eq:symp-transfer-tilde} that
\[
\widehat\Psi^{\,s}_{\mathscr G_\omega,
\widetilde{\mathscr H}_\Omega}
=
-\tau_\Omega\circ
\Psi^{\,s}_{\mathscr G_\omega,\mathscr H_\Omega}.
\]
Since $\tau_\Omega$ is a linear isomorphism
and $\mathscr D_\Omega$ is a linear subspace,
we have
\[
\begin{aligned}
&\Psi^{\,s}_{\mathscr G_\omega,\mathscr H_\Omega}
(\mathscr C_\omega)
\subseteq\mathscr D_\Omega  \qquad\Longleftrightarrow\quad
\widehat\Psi^{\,s}_{\mathscr G_\omega,
\widetilde{\mathscr H}_\Omega}
(\mathscr C_\omega)
\subseteq\tau_\Omega(\mathscr D_\Omega).
\end{aligned}
\]
Hence the assertion follows from
Theorem~\ref{thm:corrected-symplectic-criterion}.
\end{proof}

\begin{proposition}\label{prop:lambda-cond}
Let $\mathcal C\subseteq\mathbb F_q^{2n}$ be a $\Lambda$-MT code with constituent decomposition as in \eqref{eq:pi_C_notation}. Suppose that
\[
m_i=m_{i+\ell},
\qquad
\lambda_i=\lambda_{i+\ell}^{-1}
\qquad(1\le i\le\ell).
\]
Then 
\begin{itemize}
    \item $V=\widetilde V'$ and $e=t$. Moreover $\widetilde{\mathcal G_u}=\mathcal G_u$, $\widetilde{\mathcal H_v}=\mathcal G_v$ and $\widetilde{\mathcal H_v'}=\mathcal G_v'$
    \item $\mathcal C$ is symplectic self-orthogonal if and only if
        \[
        \begin{aligned}
        \mathcal C_u \subseteq\tau_u(\mathcal C_u^\perp), \; 1\le u\le s, \; \; 
        \qquad \text{and} \qquad
        \mathcal C_v \subseteq\tau_v\bigl((\mathcal C_v')^\perp\bigr),
        \;\;\;\; 
        \mathcal C_v' \subseteq\tau_{v'}(\mathcal C_v^\perp),
        \;\;\; s+1\le v\le t,
        \end{aligned}
        \]
         where $\tau_u,$ $\tau_v,$ $\tau_v'$ are the maps defined in \eqref{eq:tau-Omega} 
\end{itemize}
\end{proposition}

\begin{proof}
The equality $V=\widetilde V'$ follows immediately
from the assumptions, since
$\Lambda=\widetilde\Lambda'$ and the corresponding
component lengths are equal. Moreover, the defining
polynomials occur together with their reciprocals,
up to nonzero scalar multiples, and hence $e=t$.
The definitions of the constituent spaces also give
$\widetilde{\mathcal G}_u=\mathcal G_u$ for
$1\leq u\leq s$, and
$\widetilde{\mathcal H}_v=\mathcal G_v$,
$\widetilde{\mathcal H}_{v'}=\mathcal G_v'$
for $s+1\leq v\leq t$.

\noindent Since $V=\widetilde V'$, we have
$\widetilde\varphi'=\varphi$ and
$\widetilde\pi'=\pi$, taking the irreducible
factors in the same order. Consequently,
$\widetilde{\mathscr H}_\Omega
=\mathscr G_\Omega$ for every
$1\leq\Omega\leq r$.
Thus, the map defined in
\eqref{eq:symp-transfer-tilde} reduces to
\[
\begin{aligned}
\widehat\Psi^{\,s}_{\mathscr G_\omega,
\widetilde{\mathscr H}_\Omega}
&=P_{\mathscr G_\Omega}\circ\pi\circ\varphi
\circ\varphi^{-1}\circ\pi^{-1}
\circ\iota_{\mathscr G_\omega}\\
&=P_{\mathscr G_\Omega}
\circ\iota_{\mathscr G_\omega}\\
&=
\begin{cases}
I_{\mathscr G_\omega},
&\omega=\Omega,\\
0,&\omega\neq\Omega.
\end{cases}
\end{aligned}
\]
Hence, by Corollary~\ref{cor:symp-constituent-criterion},
$\mathcal C$ is symplectic self-orthogonal
if and only if
\[
\mathscr C_\omega
\subseteq\tau_\omega(\mathscr D_\omega),
\qquad 1\leq\omega\leq r.
\]
Substituting the constituents of
$\mathcal C$ and $\mathcal C^{\perp_E}$
from \eqref{eq:pi_C_notation} and
\eqref{eq:eucdual_notation}, respectively,
gives the stated inclusions.
\end{proof}

%========== RECORD-BREAKING AND BEST-KNOWN QUANTUM CODES ==========
\section{New and Best-Known Quantum Codes}
\label{sec:quantum-search}

Building on the constituent description of the symplectic dual obtained in
Section~\ref{sec:sympl}, we now use multi-twisted codes as classical ingredients for
quantum stabilizer codes. We first express the decomposition of the symplectic hull into a direct sum of constituent codes; then we present codes obtained, including a record-breaking ternary quantum code, by a randomized search over $\mathbb{F}_3.$ We continue with the notation of section \ref{sec:sympl}.

\subsection{The symplectic hull and quantum codes from multi-twisted codes}
\label{subsec:dim-hull}
Let $\mathcal C$ be a multi twisted code of length $2n$ over $\mathbb{F}_q$ satisfying
\[
m_i = m_{i +\ell} \qquad \lambda_i =\lambda_{i+\ell}^{-1} \qquad \text{for } \;\; 1 \leq i \leq \ell \qquad \text{and } \;\; \sum\limits_{i=1}^{\ell}m_i = n
\]
as assumed in the Proposition \ref{prop:lambda-cond}. By \cite[Thm.~3.1]{SharmaChauhanSingh}, and following the same notations
\begin{equation}\label{eq:dimC}
\mathcal{C} \cong \bigoplus_{\omega=1}^{r}\mathcal{C}_\omega \qquad and \qquad
\dim_{\mathbb{F}_q}\mathcal{C}=\sum_{\omega=1}^{r}d_\omega\dim_{\mathbb{F}_\omega}\mathcal{C}_\omega .
\end{equation}

% \noindent The symplectic hull of $\mathcal{C}$ is $\operatorname{Hull}_s(\mathcal{C})=C\cap \mathcal{C}^{\perp_s}$. Since
% $ (\widetilde{\Lambda})^{'}=\Lambda$, the code $\mathcal{C}$ and its symplectic dual $\mathcal{C}^{\perp_s}$
% decompose along the same constituent space in
% $\bigoplus_\omega \mathcal{G}_\omega$, and the constituents of
% $\mathcal{C}^{\perp_s}$ are given by Theorem~\ref{thm:symp-constituents}.

\noindent By Proposition \ref{prop:lambda-cond} the hull is itself a multi-twisted code whose constituents are the intersections of the
corresponding constituents. Writing $(\mathcal{C}^{\perp_{s}})_\omega$ for the $\omega$-th constituent of
$\mathcal{C}^{\perp_s}$ and we obtain
\begin{equation}\label{eq:hull-constituent}
\operatorname{Hull}_s(\mathcal{C})=\bigoplus_{\omega=1}^{r}
\Bigl(\mathcal{C}_\omega\cap(\mathcal{C}^{\perp_{s}})_\omega\Bigr),
\qquad
\dim_{\mathbb{F}_q}\operatorname{Hull}_s(\mathcal{C})
=\sum_{\omega=1}^{r}d_\omega
\dim_{\mathbb{F}_\omega}\!\Bigl(\mathcal{C}_\omega\cap(\mathcal{C}^{\perp_{s}})_\omega\Bigr)
\end{equation}
and the constituents of the hull are
\begin{itemize}
\item $\mathcal{C}_u\cap\tau_u\!\bigl(\mathcal{C}_u^{\perp}\bigr)$ for a self-reciprocal index $u$ for
$1\le u\le s$, that is, the symplectic hull of $\mathcal{C}_u$ inside $(\mathcal{G}_u,[\cdot,\cdot]_s \restriction_{\mathcal{G}_u \times \mathcal{G}_u})$,
\item $\mathcal{C}_v\cap\tau_v\!\bigl((\mathcal{C}_v^{'})^{\perp}\bigr)$ and $\mathcal{C}_v^{'}\cap\tau_v^{'}\!\bigl(\mathcal{C}_v^{\perp}\bigr)$ for the reciprocal pair $v$ and $v^{*}$ respectively, 
for $s+1\le v\le t$,
\item $0$ for an unpaired index $p$ with $t+1\le p\le e$, since the condition
$\Lambda_2=\Lambda_1^{-1}$ leaves no unpaired factors.
\end{itemize}

\begin{remark}\label{rem:control-e}
The hull dimension determines the length increment in Construction~X via
$2e=\dim_{\mathbb{F}_q}\mathcal{C} - \dim_{\mathbb{F}_q}\operatorname{Hull}_s(\mathcal{C})$. Because the hull splits as in~\eqref{eq:hull-constituent}, this quantity is the sum of the constituent contributions
\[
2e=\sum_{\omega=1}^{r}d_\omega
\Bigl(\dim_{\mathbb{F}_\omega}\mathcal{C}_\omega
-\dim_{\mathbb{F}_\omega}\!\bigl(\mathcal{C}_\omega\cap(\mathcal{C}^{\perp_s})_\omega\bigr)\Bigr).
\]
Choosing every constituent such that it satisfy the self-orthogonality conditions of Theorem~\ref{thm:symp-constituents} gives $e=0$, in which case $\mathcal{C}$ is symplectic self-orthogonal. Leaving a single chosen self reciprocal constituent unconstrained raises $2e$ by a controlled amount and produces a nearly self-orthogonal code in the sense of~\cite{EGLOO}. This constituent-level control of the hull dimension is the mechanism we use to supply Construction~X with codes of small $e$.
\end{remark}

\noindent Given such a code $\mathcal{C}$, its symplectic dual is computed as
$\mathcal{C}^{\perp_s}=\tau\bigl(\mathcal{C}^{\perp_E}\bigr)$ by Proposition~\ref{prop:symp-dual}. We then
apply the two constructions recalled in Section~\ref{subsec:symplectic-prelim}. When
$\mathcal{C}$ is symplectic self-orthogonal, Theorem~\ref{thm:symp-construction} produces a
stabilizer code $\mathcal{Q}(\mathcal{C})$ directly. When $\mathcal{C}$ is not symplectic
self-orthogonal, Theorem~\ref{thm:constructionX} produces $\mathcal{Q}(\mathcal{C})$ from $\mathcal{C}$
and its hull $\operatorname{Hull}_s(\mathcal{C})$, with length increment $e$ given by
$2e=\dim_{\mathbb{F}_q}\mathcal{C}-\dim_{\mathbb{F}_q}\operatorname{Hull}_s(\mathcal{C})$. For each
classical code $\mathcal{C}$ we record parameters for both $\mathcal{Q}(\mathcal{C})$ and $\mathcal{Q}(\mathcal{C}^{\perp_s})$, and
note that when $\mathcal{C}$ is symplectic self-orthogonal, its dual $\mathcal{C}^{\perp_s}$ is in not self-orthogonal unless $\mathcal{C}$ is self dual, so $\mathcal{Q}(\mathcal{C}^{\perp_s})$ is obtained through Construction~X.

\noindent The distance bounds in Theorem~\ref{thm:symp-construction} and
Theorem~\ref{thm:constructionX} are governed by the symplectic weight rather than the
Hamming weight. To evaluate them exactly we use the $\mathbb{F}_q$-linear isometry
$\phi:\mathbb{F}_q^{\,2n}\to\mathbb{F}_{q^2}^{\,n}$,
$\phi(a\mid b)_j=a_j+\beta b_j$, where $\{1,\beta\}$ is an $\mathbb{F}_q$-basis of
$\mathbb{F}_{q^2}$. Since $a_j+\beta b_j=0$ if and only if $a_j=b_j=0$ therefore we have $\operatorname{swt}(c)=\operatorname{wt}_H(\phi(c))$. In \textsc{Magma} symplectic minimum distance of a linear code over $\mathbb{F}_q$ can be computed as Hamming distance of additive code over $\mathbb{F}_{q^2}$.

\subsection{Randomized search}\label{subsec:method}

We follow the randomized-search approach with the parameter space
constrained so that the codes produced are genuinely multi-twisted codes with good parameters. The search was
carried out over $\mathbb{F}_3$, with $2 \ell = 6$ blocks and block lengths $[\,m_1,m_2,m_3\mid m_1,m_2,m_3\,]$ where at least two of $m_1,m_2,m_3$ are different; besides, we force $\Lambda_2=\Lambda_1^{-1}$. Each pair $(m_i,\lambda_i)$ is chosen so that every constituent
space $\mathcal{G}_\omega=\bigoplus_{i=1}^{2\ell}\epsilon_{\omega,i}F_\omega$ has
dimension at least $2$, which leaves enough room for nontrivial constituent codes.

In each trial, the constituent attached to one chosen factor was left unconstrained,
while the remaining constituents were forced to satisfy
self orthogonality constraint so that the hull
dimension, and hence $e$, is controlled as in Remark~\ref{rem:control-e}. We
reconstructed $\mathcal{C}$ from its constituents via the trace
formula~\cite[Thm.~6.2]{SharmaChauhanSingh}, computed $\mathcal{C}^{\perp_s}$,
$\mathcal{C}+\mathcal{C}^{\perp_s}$ and parameters of quantum codes associated to $\mathcal{C}$ and $\mathcal{C}^{\perp_s}$ with the help of Theorem~\ref{thm:symp-construction} and Theorem~\ref{thm:constructionX}. Finally, compared the resulting parameters with the best-known
bounds in Grassl's online table~\cite{Grassl}. A trial is retained as a hit when at
least one of the quantum codes (obtained from $\mathcal{C}$ or $\mathcal{C}^{\perp_S}$) either achieve or exceeds best-known minimum distance for its length and dimension. All computations are carried out in the
\textsc{Magma} computer algebra system~\cite{Magma}. Owing to computational
constraints, the search over $\mathbb{F}_3$ was capped at length $2n\le 70$. Classical
minimum distances were computed exactly, and quantum minimum distances are reported as
the lower bounds given above when exact distance computation is limited by hardware resources.

\subsection{Results over \texorpdfstring{$\mathbb{F}_3$}{F3}}\label{subsec:results}

This targeted search yielded several quantum codes matching the best-known parameters over $\mathbb{F}_3$, some of them are listed in Table~\ref{tab:bestknown1}. For each hit we
record the classical code $\mathcal{C}$ and its symplectic dual $\mathcal{C}^{\perp_s}$, whether $\mathcal{C}$ is
symplectic self-orthogonal or not, the quantum codes $\mathcal{Q}(\mathcal{C})$
and $\mathcal{Q}(\mathcal{C}^{\perp_s})$, and which of the two attains a hit.

% %%%%%%%%%%%%%%%%% generating matrix as a set %%%%%%%%%
% % $\{ (1,0,2,0,0,1) , (0,1,1,0,2,2), (0,0,0,1,2,1)\},$ $ \{ (0,1,0,0,0,1), (0,0,1,0,1,2)\}, \{ (0,1,0,0,2x+2,1),(0,0,1,0,2x+2,x+1) \},$ $\{ ( 0, 1, 0, 0, 0, $ $ 0), (0, 0, 1, 0, 0, 0), (0,0,0,0,1,0), (0,0,0,0,0,1)\},$ $\{(0,0,0,0,0,0)\}$, $\{ (0,1,0,0,2x^2,2x^3 + x^2 + 2) , (0, 0, 1, 0, x^3 + x^2 + 2x + 2, x^2 + 1)\},$ and $\{ (0 ,x^3 + x^2 + 2x + 2 ,2x^3 + x^2 + x + 1 ,0 ,2 ,x^3 + x^2 + 1)\}$ respectively.

\begin{example}[Record-breaking ternary code]\label{ex:record-breaking}
The search with $m_1 = m_4 = 1$, $m_2 = m_3 = m_5 = m_6 = 16$, and
$\Lambda = (2,1,1,2,1,1)$ over $\mathbb{F}_3$ produced a ternary multi-twisted
code $\mathcal{C}$ with parameters $[66,29,11]_3$; its symplectic dual
$\mathcal{C}^{\perp_s}$ and the sum $\mathcal{C} + \mathcal{C}^{\perp_s}$ have
parameters $[66,37,10]_3$ and $[66,39,9]_3$, respectively. Since
$\dim_{\mathbb{F}_3} \operatorname{Hull}_s(\mathcal{C}) = 27$, we have
$2e = 29 - 27 = 2$, so $e = 1$. The symplectic Construction~X \cite[Theorem~III.4]{EGLOO} then gives a
$[\![34, 5, d(\mathcal{Q})]\!]_3$ quantum code with
$d(\mathcal{Q}) \ge \min\bigl\{\, d_S(\mathcal{C}^{\perp_s}),\
d_S(\mathcal{C} + \mathcal{C}^{\perp_s}) + 1 \,\bigr\} = \min\{10,\ 9+1\} = 10$.
To obtain the exact quantum distance, we formed the extended symplectic
self-orthogonal code described in the proof of Construction~X and computed the
minimum distance of the associated stabilizer code in Magma and obtained 
$d(\mathcal{Q}) = 10$. Hence $\mathcal{Q}$ has parameters
$[\![34,5,10]\!]_3$, which improves on the previously best-known ternary quantum
code of length $34$ and dimension $5$, whose minimum distance was $9$ in
Grassl's table~\cite{Grassl}.

 We now determine the constituent decomposition of $\mathcal{C}$. Over
$\mathbb{F}_3$ we have $(x - 2) = (x + 1)$, and
$
x^{16} - 1 = (x+1)(x+2)(x^2+1)(x^2+x+2)(x^2+2x+2)(x^4+x^2+2)(x^4+2x^2+2),
$
so the distinct monic irreducible factors of the blocks $x^{m_i} - \lambda_i$
($1 \le i \le 6$) are these seven polynomials. Among them $x+1$, $x+2$, and
$x^2+1$ are self-reciprocal, while $\{x^2+x+2,\, x^2+2x+2\}$ and
$\{x^4+x^2+2,\, x^4+2x^2+2\}$ form reciprocal pairs; since
$\Lambda_2 = \Lambda_1^{-1}$, no factors are unpaired. Accordingly, write
$
g_1 = x+1, \; g_2 = x+2, \; g_3 = x^2+1,
$
and let $\{g_4, g_4^*\} = \{x^2+x+2,\ x^2+2x+2\}$ and
$\{g_5, g_5^*\} = \{x^4+x^2+2,\ x^4+2x^2+2\}$.
For $1 \le \omega \le 5$ set $F_\omega = \mathbb{F}_3[x]/\langle g_\omega \rangle$,
and $F_4' = \mathbb{F}_3[x]/\langle g_4^* \rangle$,
$F_5' = \mathbb{F}_3[x]/\langle g_5^* \rangle$; then
\[
F_1 = F_2 = \mathbb{F}_3, \qquad
F_3 \cong F_4 \cong F_4' \cong \mathbb{F}_9, \qquad
F_5 \cong F_5' \cong \mathbb{F}_{81}.
\]
Since $x^{m_i} - \lambda_i = x+1$ for $i \in \{1,4\}$ and $(x^{16}-1)$ for
$i \in \{2,3,5,6\}$, the factor $g_1 = x+1$ divides every block, whereas each
remaining factor divides only the four blocks each corresponds to $(x^{16}-1)$. The
multiplicity vectors are therefore
$
(\epsilon_{1,1},\dots,\epsilon_{1,6}) = (1,1,1,1,1,1), \;
(\epsilon_{\omega,1},\dots,\epsilon_{\omega,6}) = (0,1,1,0,1,1)
$
for $\omega \in \{2,3,4,5\}$ and the
constituent spaces are
\[
\mathcal{G}_1 = (F_1,F_1,F_1,F_1,F_1,F_1), \qquad
\mathcal{G}_\omega = (0,F_\omega,F_\omega,0,F_\omega,F_\omega) \quad \text{ for } \omega \in \{2,3,4,5\},
\]
\[
\mathcal{G}_4' = (0,F_4',F_4',0,F_4',F_4'), \qquad
\mathcal{G}_5' = (0,F_5',F_5',0,F_5',F_5'),
\]
with $\dim_{F_1} \mathcal{G}_1 = 6$ and
$\dim_{F_\omega} \mathcal{G}_\omega = \dim_{F_v'} \mathcal{G}_v' = 4$ otherwise.
For each of the seven factors, the generator matrix of the associated
constituent code $\mathcal{C}_\omega$ over its field are listed in
Table~\ref{tab:New_Code}; these constituents assemble to $\mathcal{C}$. Since each $\lambda_i$ is self-inverse and $m_i = m_{i+\ell}$,
$\lambda_i = \lambda_{i+\ell}$ for $1 \le i \le \ell$, the multi-twisted module
$\widetilde{V'}$ underlying the symplectic dual (Remark~\ref{rem:symp-dual-module}) coincides with $V$; hence $V$ and
$\widetilde{V'}$ have the same constituent decomposition, with identical
constituent fields $F_\omega$ and constituent spaces $\mathcal{G}_\omega$. In
particular, $\mathcal{C}^{\perp_s}$ decomposes along the same constituent spaces
as $\mathcal{C}$.
\end{example}

\setlength{\tabcolsep}{20pt}
\begin{table}[htbp]
    \centering
    
    \begin{tabular}{|c|c|}
    \hline
    factor & Constituent code\\
    \hline
        & \\ 
        $x+1$ & $\begin{bmatrix} 
                    1 & 0 & 2 & 0 & 0 & 1 \\ 
                    0 & 1 & 1 & 0 & 2 & 2 \\
                    0 & 0 & 0 & 1 & 2 & 1
                    \end{bmatrix}$ \\
            & \\        
        \hline
            & \\ 
        $x+2$ & $\begin{bmatrix} 
                    0 &1 &0 &0 &0 &1 \\ 
                    0 &0 &1 &0 &1 &2 
                    \end{bmatrix}$ \\
            & \\ 
        \hline
           & \\
        $x^2+1$ &   $\begin{bmatrix} 
                    0 &1 &0 &0 &2x +2 & 1 \\ 
                    0 &0 &1 & 0 & 2x +2 &  x+1  
                    \end{bmatrix}$ \\ 
            & \\ 
        \hline
           & \\
        $x^2+x+2$ &  $\begin{bmatrix} 
            0     &1     &0     &0     &0   &0 \\ 
            0     &0     &1     &0     &0     &0\\
            0     &0     &0     &0     &1     &0 \\
            0     &0     &0     &0     &0     &1
            \end{bmatrix}$\\
            & \\ 
        \hline
           & \\
       $x^2+2x+2$   & $\begin{bmatrix} 
            0     &0     &0     &0     &0   &0 \\ 
            \end{bmatrix}$\\
            & \\ 
        \hline
           & \\
        $x^4+x^2+2$ & $\begin{bmatrix} 
            0 &1 &0& 0& 2x^2 &2x^3 + x^2 + 2 \\ 
            0 &0 &1 &0 &x^3 + x^2 + 2x + 2 &x^2 + 1
            \end{bmatrix}$\\
           & \\ 
        \hline
           & \\
        $x^4+2x^2+2$ & $\begin{bmatrix} 
            0 &x^3 + x^2 + 2x + 2 &2x^3 + x^2 + x + 1 &0 &2 &x^3 + x^2 + 1 \\
            \end{bmatrix}$\\
          & \\ 
        \hline 
    \end{tabular}

    \caption{Generator matrices of the constituent codes $\mathcal{C}_\omega$ associated with the factors $g_1, g_2, g_3, g_4, g_4^*, g_5, g_5^*$ for the record-breaking code presented in Example~\ref{ex:record-breaking}. Within each row, the variable $x$ denotes the root $x+\langle g_\omega\rangle$ (represented as $\$.1$ in \textsc{Magma}) of $g_\omega$ in the extension field $F_\omega=\mathbb{F}_3[x]/\langle g_\omega\rangle$, which is used as a generator of $F_\omega$ over the base field $\mathbb{F}_3$. To reconstruct the MT code defined by the constituents provided in Table \ref{tab:New_Code} in $\mathbb{F}_q^n$, \cite[Theorem 6.2]{SharmaChauhanSingh} is used with the root as $x+\langle g_\omega\rangle$ (represented as $\$.1$ in \textsc{Magma}). For finding the exact quantum distance, the extended quantum code is obtained using the construction used in the proof of The symplectic Construction~X \cite[Theorem~III.4]{EGLOO}.
    } \label{tab:New_Code}
\end{table}
    
\begin{table}[htbp]
\centering
\small
\setlength{\tabcolsep}{5pt}
\renewcommand{\arraystretch}{1.2}
 \par\vspace{5pt}

\begin{tabular}{|cccc @{\hspace{1.25em}} | |@{\hspace{1.25em}} cccc |}
\hline
Classical & Quantum & $e$ & $(m_1, m_2, m_3)$ & Classical & Quantum & $e$ & $(m_1, m_2, m_3)$ \\
$[2n,k,d_S]_3$ & $[[n,k,d]]_3$ & & & $[2n,k,d_S]_3$ & $[[n,k,d]]_3$ & & \\
\hline
$[34,15,6]_3$ & $[[17,2,6]]_3$  & $0$ & $(1,8,8)$ & $[36,7,9]_3$   & $[[18,11,3]]_3$ & $0$ & $(2,8,8)$ \\
$[34,12,8]_3$ & $[[17,5,5]]_3$  & $0$ & $(1,8,8)$ & $[36,18,6]_3$  & $[[19,1,7]]_3$  & $1$ & $(2,8,8)$ \\
$[34,9,9]_3$  & $[[17,8,4]]_3$  & $0$ & $(1,8,8)$ & $[36,13,6]_3$  & $[[19,6,5]]_3$  & $1$ & $(2,8,8)$ \\
$[34,7,9]_3$  & $[[17,10,3]]_3$ & $0$ & $(1,8,8)$ & $[36,12,8]_3$  & $[[19,7,5]]_3$  & $1$ & $(2,8,8)$ \\
$[34,15,7]_3$ & $[[18,3,6]]_3$  & $1$ & $(1,8,8)$ & $[36,10,8]_3$  & $[[19,9,4]]_3$  & $1$ & $(2,8,8)$ \\
$[34,13,7]_3$ & $[[18,5,5]]_3$  & $1$ & $(1,8,8)$ & $[36,9,8]_3$   & $[[19,10,4]]_3$ & $1$ & $(2,8,8)$ \\
$[34,12,8]_3$ & $[[18,6,5]]_3$  & $1$ & $(1,8,8)$ & $[36,7,8]_3$   & $[[19,12,3]]_3$ & $1$ & $(2,8,8)$ \\
$[34,9,9]_3$  & $[[18,9,4]]_3$  & $1$ & $(1,8,8)$ & $[36,10,8]_3$  & $[[20,10,4]]_3$ & $2$ & $(2,8,8)$ \\
$[34,7,8]_3$  & $[[18,11,3]]_3$ & $1$ & $(1,8,8)$ & $[40,10,12]_3$ & $[[20,10,4]]_3$ & $0$ & $(4,8,8)$ \\
$[34,13,5]_3$ & $[[19,6,5]]_3$  & $2$ & $(1,8,8)$ & $[40,9,8]_3$   & $[[20,11,4]]_3$ & $0$ & $(4,8,8)$ \\
$[34,10,8]_3$ & $[[19,9,4]]_3$  & $2$ & $(1,8,8)$ & $[40,7,12]_3$  & $[[20,13,3]]_3$ & $0$ & $(4,8,8)$ \\
$[36,15,8]_3$ & $[[18,3,6]]_3$  & $0$ & $(2,8,8)$ & $[40,16,8]_3$  & $[[21,5,6]]_3$  & $1$ & $(4,8,8)$ \\
$[36,13,8]_3$ & $[[18,5,5]]_3$  & $0$ & $(2,8,8)$ & $[40,10,8]_3$  & $[[21,11,4]]_3$ & $1$ & $(4,8,8)$ \\
$[36,12,6]_3$ & $[[18,6,5]]_3$  & $0$ & $(2,8,8)$ & $[40,7,8]_3$   & $[[21,14,3]]_3$ & $1$ & $(4,8,8)$ \\
$[36,9,12]_3$ & $[[18,9,4]]_3$  & $0$ & $(2,8,8)$ & $[42,16,9]_3$  & $[[21,5,6]]_3$  & $0$ & $(1,10,10)$ \\

$[42,13,10]_3$ & $[[21,8,5]]_3$  & $0$ & $(1,10,10)$ & $[50,7,15]_3$  & $[[25,18,3]]_3$ & $0$ & $(5,10,10)$ \\
$[42,12,10]_3$ & $[[21,9,5]]_3$  & $0$ & $(1,10,10)$ & $[50,17,10]_3$ & $[[26,9,6]]_3$  & $1$ & $(5,10,10)$ \\
$[42,10,11]_3$ & $[[21,11,4]]_3$ & $0$ & $(1,10,10)$ & $[50,16,12]_3$ & $[[26,10,6]]_3$ & $1$ & $(5,10,10)$ \\
$[42,9,10]_3$  & $[[21,12,4]]_3$ & $0$ & $(1,10,10)$ & $[50,10,15]_3$ & $[[26,16,4]]_3$ & $1$ & $(5,10,10)$ \\
$[42,7,11]_3$  & $[[21,14,3]]_3$ & $0$ & $(1,10,10)$ & $[50,7,10]_3$  & $[[26,19,3]]_3$ & $1$ & $(5,10,10)$ \\
$[42,17,9]_3$  & $[[22,5,6]]_3$  & $1$ & $(1,10,10)$ & $[58,17,14]_3$ & $[[29,12,6]]_3$ & $0$ & $(1,14,14)$ \\
$[42,13,11]_3$ & $[[22,9,5]]_3$  & $1$ & $(1,10,10)$ & $[58,16,14]_3$ & $[[29,13,6]]_3$ & $0$ & $(1,14,14)$ \\
$[42,10,10]_3$ & $[[22,12,4]]_3$ & $1$ & $(1,10,10)$ & $[58,11,15]_3$ & $[[29,18,4]]_3$ & $0$ & $(1,14,14)$ \\
$[42,17,9]_3$  & $[[23,6,6]]_3$  & $2$ & $(1,10,10)$ & $[58,10,15]_3$ & $[[29,19,4]]_3$ & $0$ & $(1,14,14)$ \\
$[42,7,11]_3$  & $[[23,16,3]]_3$ & $2$ & $(1,10,10)$ & $[58,5,15]_3$  & $[[29,24,2]]_3$ & $0$ & $(1,14,14)$ \\
$[50,20,10]_3$ & $[[25,5,7]]_3$  & $0$ & $(5,10,10)$ & $[58,17,14]_3$ & $[[30,13,6]]_3$ & $1$ & $(1,14,14)$ \\
$[50,17,10]_3$ & $[[25,8,6]]_3$  & $0$ & $(5,10,10)$ & $[58,11,15]_3$ & $[[30,19,4]]_3$ & $1$ & $(1,14,14)$ \\
$[50,13,14]_3$ & $[[25,12,5]]_3$ & $0$ & $(5,10,10)$ & $[58,18,8]_3$  & $[[31,13,6]]_3$ & $2$ & $(1,14,14)$ \\
$[50,11,14]_3$ & $[[25,14,4]]_3$ & $0$ & $(5,10,10)$ & $[66,11,16]_3$ & $[[35,24,4]]_3$ & $2$ & $(1,16,16)$ \\
$[50,10,15]_3$ & $[[25,15,4]]_3$ & $0$ & $(5,10,10)$ & $[66,25,12]_3$ & $[[33,8,8]]_3$ & $0$ & $(1,16,16)$ \\
\hline
\end{tabular}
\caption{Ternary quantum codes from symplectic self-orthogonal and nearly
self-orthogonal multi-twisted codes over $\mathbb{F}_3$ whose parameters meet the
best known minimum distances in Grassl's table. All rows use $\Lambda=(2,1,1,2,1,1)$ as the twist
vector and $M=(m_1,m_2,m_3,m_1,m_2,m_3)$ as the block lengths, $e$ is the increment length of
Construction~X.}
\label{tab:bestknown1}
\end{table}

Although limited in scale, these results show that multi-twisted codes, with their
unequal block lengths and independent twists, are source of good quantum
stabilizer codes, and they motivate a larger search over the full multi-twisted
parameter space once greater computational resources become available.

\begin{remark}
Note that the reconstruction of the multi-twisted code $\mathcal{C}$ from its constituent codes $\mathcal{C}_\omega$ using \cite[Theorem 6.2]{SharmaChauhanSingh} depends on the choice of the root $g_\omega$ in the extension field $F_\omega$. Different selections of roots correspond to different codes. While the resulting classical codes may share the same basic parameters (e.g., an $[n, k, d]$ of $[66, 29, 11]$), the specific trace map yields multi-twisted codes with distinct symplectic duals ($\mathcal{C}^{\perp_S}$) and hull structures. Consequently, the choice of root critically dictates the parameters of the resulting quantum code. For instance, by varying the roots during our search, the same base constituent code structure yielded entirely different quantum parameters, including a $[[34, 5, 9]]$ code and a $[[38, 9, d]]$ code (with $d \leq 8$), other than the record-breaking parameters documented in Table \ref{tab:New_Code}.  For completeness, the full generator matrix of the $\mathbb{F}_q$-linear MT code obtained via reconstruction with root $x + \langle g_\omega \rangle$ (\$.1 in \textsc{Magma}), which yields the record-breaking quantum code (Example~\ref{ex:record-breaking}), is provided in Appendix \ref{appendix:A}.
\end{remark}

%======================= CONCLUSION =======================
\section{Conclusion}\label{sec:conclusion}

In this article, we establish an improved necessary and sufficient criterion for Euclidean self-orthogonality in Theorem \ref{thm:corrected-euclidean-criterion} using $\mathbb F_q$-linear maps between the spaces corresponding to constituents of an MT-code and its Euclidean dual. Further We established the symplectic dual theory of multi-twisted codes over $\mathbb{F}_q$ at the constituent level, using the Euclidean framework of ~\cite{SharmaChauhanSingh}. The central tool is the map $\tau$ on the doubled multi-twisted module, which satisfies $\mathcal{C}^{\perp_s}=\tau(\mathcal{C}^{\perp_E})=\tau(\mathcal{C})^{\perp_E}$ and constituent maps
$\tau_\omega$. Through this, Theorem~\ref{thm:symp-constituents} expresses the
symplectic dual as an explicit direct sum over constituents and yields necessary and sufficient conditions for symplectic self-orthogonality at constituent level, provided in Theorem~\ref{thm:corrected-symplectic-criterion}. The same description
gives a constituent-level formula for the dimension of the symplectic hull, through
which the length increment $e$ of Construction~X can be controlled using
constituents (Remark~\ref{rem:control-e}).

As an application, a randomized search over multi-twisted codes over $\mathbb{F}_3$
produced numerous parameters of quantum stabilizer codes meeting the best known minimum distances in Grassl's
table~\cite{Grassl}, together with a record-breaking
code $[\![34,5,10]\!]_3$ obtained from a nearly self-orthogonal multi-twisted code via
the symplectic Construction~X of~\cite[Theorem~III.4]{EGLOO}.

A search over the full multi-twisted parameter space,
with distinct block lengths and twists subject to $\Lambda_1=\Lambda_2^{-1}$, is the
most immediate next step and the setting in which the added flexibility of
multi-twisted codes over QC and QT codes is expected to yield further record-breaking
parameters. The hull-control mechanism of Remark~\ref{rem:control-e} also suggests a structured search rather than a completely random one, prescribing $e$ in advance and choosing constituent deterministically to meet the requirements. Finally, it would be of interest to relate the constituent structure to the performance of the resulting codes in fault-tolerant quantum computing.

\section*{Data Availability}
The complete computational data associated with this work, including the parameters $(m_i,\lambda_i)$, constituent data, generator matrices of all reported classical codes, and the \textsc{Magma} scripts used in the search and verification procedures, are available in the GitHub repository \url{https://github.com/The-Kislay/Quantum_MT_code.git}. The repository is intended to support the reproducibility of the results presented in this paper and to facilitate further research on MT codes and their quantum counterparts. Currently, the repository is private, but access can be obtained from the authors upon reasonable request. We plan to make it fully public in the future.

\vspace{1em}
\noindent\textbf{Conflict of Interest.} Both authors declare that they have no conflict of interest.

% \section*{Acknowledgements}
% Add your acknowledgements here

\bibliographystyle{IEEEtran} % Ensure you use the IEEEtran bibliography style
\bibliography{references} 
\nocite{*}

\newpage
\section*{Appendilx}
\appendix
\section{Generation matrix of \texorpdfstring{$[[34,5,10]]_3$}{[[34,5,10]]3} code}
\label{appendix:A}
\begin{verbatim}
--- 1. Initialization Parameters ---
Base Field (F):                Finite field of size 3
Block Lengths (M_list):        [ 1, 16, 16, 1, 16, 16 ]
Twist Constants (lambda_list): [ 2, 1, 1, 2, 1, 1 ]

--- 2. Generator Matrix (G) ---

[1 0 0 0 0 0 0 0 0 0 0 0 0 0 0 0 0 0 0 0 0 0 0 0 0 0 2 2 0 2 2 1 2 0 0 0 0 1 2 2 0 2 2 1 0
1 1 0 2 0 0 0 1 1 1 0 2 1 2 0 0 0 2 2 2 2]
[0 1 0 0 0 0 0 0 0 0 0 0 0 0 0 2 2 0 0 0 0 0 0 0 0 0 2 0 1 0 0 1 0 0 0 0 2 0 1 2 2 2 1 1 0
1 0 2 0 2 0 0 1 0 0 1 1 1 2 0 2 1 1 0 2 1]
[0 0 1 0 0 0 0 0 0 0 0 0 0 0 0 2 1 0 0 0 0 0 0 0 0 0 2 2 1 1 0 1 1 0 0 0 0 0 0 0 0 0 1 2 2
2 0 2 1 1 0 0 0 0 1 1 0 0 2 2 1 2 0 1 0 1]
[0 0 0 1 0 0 0 0 0 0 0 0 0 0 0 1 0 0 0 0 0 0 0 0 0 0 0 0 0 0 2 2 1 0 0 0 0 0 0 2 1 1 2 0 2
1 2 2 2 2 0 0 0 2 2 1 2 2 1 1 0 0 0 1 0 0]
[0 0 0 0 1 0 0 0 0 0 0 0 0 0 0 0 1 0 0 0 0 0 0 0 0 0 2 1 2 2 1 2 2 0 0 0 1 2 2 1 0 2 0 2 2
1 2 0 0 0 0 0 2 0 0 0 2 1 0 0 2 1 1 1 1 0]
[0 0 0 0 0 1 0 0 0 0 0 0 0 0 0 1 1 0 0 0 0 0 0 0 0 0 2 1 1 0 1 0 2 0 0 0 1 0 1 2 0 2 0 2 1
0 2 2 1 2 0 0 0 2 2 1 1 2 1 1 0 0 2 0 2 0]
[0 0 0 0 0 0 1 0 0 0 0 0 0 0 0 1 2 0 0 0 0 0 0 0 0 0 2 1 1 2 2 0 0 0 0 0 2 1 1 1 0 1 1 2 2
0 0 2 2 2 0 0 0 0 1 0 2 1 2 2 1 1 1 1 1 1]
[0 0 0 0 0 0 0 1 0 0 0 0 0 0 0 2 0 0 0 0 0 0 0 0 0 0 2 2 2 1 2 0 0 0 0 0 0 0 1 0 2 1 0 2 0
1 2 2 1 0 0 0 0 2 1 2 2 1 2 2 0 1 0 1 1 0]
[0 0 0 0 0 0 0 0 1 0 0 0 0 0 0 0 2 0 0 0 0 0 0 0 0 0 0 2 2 2 1 2 0 0 0 0 0 0 0 1 0 2 1 0 2
0 1 2 2 1 0 0 0 0 2 1 2 2 1 2 2 0 1 0 1 1]
[0 0 0 0 0 0 0 0 0 1 0 0 0 0 0 2 2 0 0 0 0 0 0 0 0 0 2 0 0 2 2 2 2 0 0 0 1 2 2 2 1 0 2 2 2
2 1 0 0 2 0 0 0 2 1 0 0 1 0 1 0 2 2 1 0 0]
[0 0 0 0 0 0 0 0 0 0 1 0 0 0 0 2 1 0 0 0 0 0 0 0 0 0 0 1 2 1 1 0 2 0 0 0 0 1 2 0 1 0 1 0 2
0 2 2 0 2 0 0 2 0 1 1 0 2 2 1 2 0 2 1 0 1]
[0 0 0 0 0 0 0 0 0 0 0 1 0 0 0 1 0 0 0 0 0 0 0 0 0 0 2 2 1 0 0 0 0 0 0 0 2 0 2 2 1 2 2 0 0
1 0 2 2 1 0 0 2 1 0 2 0 1 1 0 0 2 2 1 0 0]
[0 0 0 0 0 0 0 0 0 0 0 0 1 0 0 0 1 0 0 0 0 0 0 0 0 0 0 2 2 1 0 0 0 0 0 0 2 1 1 2 0 2 1 2 2
2 2 0 0 0 0 0 0 2 1 0 2 0 1 1 0 0 2 2 1 0]
[0 0 0 0 0 0 0 0 0 0 0 0 0 1 0 1 1 0 0 0 0 0 0 0 0 0 1 0 1 2 1 2 0 0 0 0 1 2 0 2 0 1 1 0 2
1 2 0 0 1 0 0 2 0 2 0 2 1 1 1 2 2 2 2 0 0]
[0 0 0 0 0 0 0 0 0 0 0 0 0 0 1 1 2 0 0 0 0 0 0 0 0 0 1 1 2 1 2 0 2 0 0 0 0 0 2 1 1 2 2 0 2
0 2 0 1 2 0 0 2 2 0 1 2 1 2 1 2 1 1 2 0 2]
[0 0 0 0 0 0 0 0 0 0 0 0 0 0 0 0 0 1 0 0 0 0 0 0 0 0 1 2 1 1 2 0 0 0 0 0 0 2 0 2 1 1 2 0 2
2 1 2 1 1 0 0 1 0 2 2 2 1 2 1 2 2 2 2 0 0]
[0 0 0 0 0 0 0 0 0 0 0 0 0 0 0 0 0 0 1 0 0 0 0 0 0 0 0 1 2 1 1 2 0 0 0 0 2 2 0 0 0 2 0 2 2
1 0 1 0 2 0 0 0 1 0 2 2 2 1 2 1 2 2 2 2 0]
[0 0 0 0 0 0 0 0 0 0 0 0 0 0 0 0 0 0 0 1 0 0 0 0 0 0 0 0 1 2 1 1 2 0 0 0 1 0 1 0 2 2 0 0 0
0 0 0 0 2 0 0 0 0 1 0 2 2 2 1 2 1 2 2 2 2]
[0 0 0 0 0 0 0 0 0 0 0 0 0 0 0 0 0 0 0 0 1 0 0 0 0 0 1 2 1 2 1 1 1 0 0 0 1 1 2 0 0 2 2 0 0
0 0 2 0 0 0 0 2 1 1 0 1 2 2 0 1 2 2 1 1 1]
[0 0 0 0 0 0 0 0 0 0 0 0 0 0 0 0 0 0 0 0 0 1 0 0 0 0 2 2 1 0 0 1 1 0 0 0 0 2 1 0 2 2 0 2 1
1 2 1 1 2 0 0 1 1 0 2 2 1 2 1 0 1 1 0 2 2]
[0 0 0 0 0 0 0 0 0 0 0 0 0 0 0 0 0 0 0 0 0 0 1 0 0 0 2 0 1 0 1 0 1 0 0 0 1 2 1 2 1 0 1 0 1
0 2 0 2 2 0 0 0 2 1 1 2 0 0 1 0 2 1 2 2 1]
[0 0 0 0 0 0 0 0 0 0 0 0 0 0 0 0 0 0 0 0 0 0 0 1 0 0 2 0 2 0 1 1 0 0 0 0 1 0 1 2 0 2 2 1 2
0 1 0 1 0 0 0 1 2 1 2 0 2 0 2 1 0 1 2 0 0]
[0 0 0 0 0 0 0 0 0 0 0 0 0 0 0 0 0 0 0 0 0 0 0 0 1 0 0 2 0 2 0 1 1 0 0 0 0 1 0 1 2 0 2 2 1
2 0 1 0 1 0 0 0 1 2 1 2 0 2 0 2 1 0 1 2 0]
[0 0 0 0 0 0 0 0 0 0 0 0 0 0 0 0 0 0 0 0 0 0 0 0 0 1 2 1 1 2 0 0 1 0 0 0 2 0 2 1 1 2 0 2 2
1 2 1 1 0 0 0 2 0 2 0 2 1 1 1 1 0 2 1 1 2]
[0 0 0 0 0 0 0 0 0 0 0 0 0 0 0 0 0 0 0 0 0 0 0 0 0 0 0 0 0 0 0 0 0 1 0 0 2 0 1 2 2 2 0 0 2
0 1 2 2 2 0 0 1 0 2 1 1 1 0 0 1 0 2 1 1 1]
[0 0 0 0 0 0 0 0 0 0 0 0 0 0 0 0 0 0 0 0 0 0 0 0 0 0 0 0 0 0 0 0 0 0 1 0 1 1 2 0 2 2 1 0 1
1 2 0 2 2 0 0 0 0 0 0 0 0 0 0 0 0 0 0 0 0]
[0 0 0 0 0 0 0 0 0 0 0 0 0 0 0 0 0 0 0 0 0 0 0 0 0 0 0 0 0 0 0 0 0 0 0 1 1 2 0 2 2 1 0 1 1
2 0 2 2 1 0 0 0 0 0 0 0 0 0 0 0 0 0 0 0 0]
[0 0 0 0 0 0 0 0 0 0 0 0 0 0 0 0 0 0 0 0 0 0 0 0 0 0 0 0 0 0 0 0 0 0 0 0 0 0 0 0 0 0 0 0 0
0 0 0 0 0 1 0 1 1 2 0 2 2 1 0 1 1 2 0 2 2]
[0 0 0 0 0 0 0 0 0 0 0 0 0 0 0 0 0 0 0 0 0 0 0 0 0 0 0 0 0 0 0 0 0 0 0 0 0 0 0 0 0 0 0 0 0
0 0 0 0 0 0 1 1 2 0 2 2 1 0 1 1 2 0 2 2 1]

--- 3. Classical Code (C)  ---
Length (n):    66
Dimension (k): 29

--- 4. Symplectic Dual (C_perp) Parameters ---
Length (n):        66
Dimension (n-k):   37
distance (d_perp): 10

--- 5. Hull and Sum Code  ---
distance of C+C_perp: 9
Dimension of Hull:    27

--- 6. Quantum Code Parameters & Signatures ---
Extension parameter (2e):      2
Quantum Length (nq):              34
Quantum Dimension (kq):           5
Quantum Distance Bound (dq_lb):   >= 10
Exact Quantum distance:           10

====================================================================
                      QUANTUM CODE PARAMETERS
                          [[ 34, 5, 10 ]]
====================================================================
\end{verbatim}

To reconstruct the MT code defined by the constituents provided in Table \ref{tab:New_Code} in $\mathbb{F}_q^n$, \cite[Theorem 6.2]{SharmaChauhanSingh} is used with the root as $x+\langle g_\omega\rangle$ (represented as $\$.1$ in \textsc{Magma}). For finding the exact quantum distance, the extended quantum code is obtained using the construction used in the proof of The symplectic Construction~X \cite[Theorem~III.4]{EGLOO}.

\end{document}